\documentclass[submitting]{nst}

\usepackage{amssymb}
\usepackage{graphicx}
\usepackage{graphics}
\usepackage{amsmath}
\usepackage{placeins}
\usepackage{hyperref}
\usepackage{multirow}
\usepackage{xcolor}
\usepackage{pifont}

\usepackage{subfigure,dcolumn}
\usepackage{epstopdf}
\usepackage{mhchem}
\usepackage{upgreek}
\usepackage[T2A,T1]{fontenc}
\usepackage{listings}
\begin{document}

\title{Development of an S-band parallel-coupled polarizable transverse deflecting cavity}

\author{Qizhang~Huang}
\author{Linlin~Wei}
\author{Jiahang~Shao}
\email[Corresponding author, ]{shaojiahang@mail.iasf.ac.cn}
\author{Zongbin~Li}
\author{Yong~Yu}
\author{Jitao~Sun}
\author{Wei~Wei}
\author{Wei~Wang}
\affiliation{Institute of Advanced Light Source Facilities, Shenzhen, China 518107}

\author{Jiayue~Yang}
\author{Weiqing~Zhang}
\author{Xueming~Yang}
\affiliation{Dalian Institute of Chemical Physics, Chinese Academy of Sciences, Dalian, China 116023}

\author{Hao~Zha}
\author{Jiaru~Shi}
\author{Huaibi~Chen}
\affiliation{Department of Engineering Physics, Tsinghua University, Beijing, China 100084}

\begin{abstract}
	Transverse deflecting cavities (TDCs) are important tools for beam manipulation and diagnostics, as they imprint a time-dependent transverse kick on a charged bunch via radio-frequency (RF) electromagnetic fields in transverse modes. The polarization, defined by the orientation of the electric field, is a key figure of merit of a TDC, as it determines the deflection direction. In conventional TDCs, the polarization is fixed by separating the orthogonally degenerate modes using asymmetric cell geometries and by employing mode launchers that couple the input RF power to the desired mode. Recently, the requirements of multi-dimensional phase space reconstruction for advanced beam diagnostics and high-speed pencil beam scanning in proton therapy have driven the development of novel TDCs with variable polarization. We therefore propose an S-band parallel-coupled TDC, in which two chains of asymmetric cells providing horizontal and vertical deflections are independently fed by waveguides, allowing the polarization to be controlled by adjusting their relative amplitude and phase. This design offers several advantages, including high fabrication feasibility, single-frequency operation, compactness, and high shunt impedance. Two prototype structures are currently under development to demonstrate the key technologies and to perform proof-of-principle experiments in a free-electron-laser facility. This manuscript presents the detailed design of the polarizable TDC system.
	
\end{abstract}


\maketitle

\nolinenumbers

\section{Introduction}\label{sec.I}
Transverse deflecting cavities typically operate in $TM_{11}$-like dipole modes, in which the electromagnetic fields imprint a time-dependent transverse momentum to a traversing charged bunch~\cite{Shi_Thesis,Tan_Thesis}. The direction of the momentum change, referred to as the deflection direction or the TDC polarization, is parallel to the electric field and perpendicular to the magnetic field according to the equation of motion. To control the polarization and suppress excitation of the orthogonally degenerate mode, conventional TDCs typically employ asymmetric cells that introduce a frequency separation between the degenerate modes. The corresponding mode launcher is designed to ensure proper coupling between the desired deflecting mode in the TDC cells and the waveguide mode from the RF power source~\cite{Loew_Note1965,Emma_Note2000,Alesini_NIMA2006,Zhang_CPC2008,Shi_NIMA2009,Belomestnykh_NIMA2010,Dolgashev_PRAB2014,Craievich_IEEE2015,Ego_NIMA2015,Tan_NIMA2019,Woolley_PRAB2020,Lin_NST2021}. Therefore, the polarization of conventional TDCs is fixed and cannot be adjusted during operation.

Conventional TDCs enable a variety of time-resolved beam manipulation techniques. Representative applications include RF separators for discriminating particles with small velocity differences~\cite{Panofsky_Note1956,Foelsche_RSI1967,Fieguth_IEEE1975}, RF choppers for obtaining short bunches from long beam~\cite{Haimson_LINAC1966,Qiu_UM2016}, crab-crossing schemes for improving collision luminosity in high-energy colliders~\cite{Palmer_Note1988,Oide_PRA1989,Funakoshi_Note2014}, generation of sub-picosecond X-ray pulses from relatively long bunches in synchrotron light sources~\cite{Zholents_NIMA1999,Borland_PRAB2005}, on-axis injection for storage rings with small dynamic aperture~\cite{Kim_PRAB2019,Wang_NST2023}, and emittance-exchange schemes for tailoring the longitudinal phase space~\cite{Cornacchia_PRAB2002,Ha_PRL2017,Jimin_PRL2022}.

Conventional TDCs are also essential tools for beam diagnostics, particularly in high-brightness electron sources and free-electron lasers (FELs), where longitudinal beam properties are critical. They have been widely used for measuring bunch length, longitudinal profile, and longitudinal phase space of electron beams~\cite{Emma_Note2000,Alesini_NIMA2006,Zhang_CPC2008,Belomestnykh_NIMA2010,Dolgashev_PRAB2014,Craievich_IEEE2015,Ego_NIMA2015,Tan_NIMA2019,Lin_NST2021,Hamison_AAC2002}. The time-dependent transverse kick provided by TDCs has also been established as a fundamental technique for measuring slice emittance~\cite{Rohrs_PRAB2009}, slice energy spread~\cite{Qian_PRAB2022}, three-dimensional bunch distribution~\cite{Shi_NIMA2014}, and X-ray pulse duration~\cite{Ding_PRAB2011,Behrens_NC2014}. With the rapid development of artificial intelligence techniques in the accelerator community, the longitudinal information obtained from TDCs is becoming increasingly important for real-time feedback in large-scale facilities~\cite{Scheinker_PRL2018,Scheinker_JINST2022} and for prediction of beam properties~\cite{Emma_PRAB2018,Roussel_PRAB2024}.

Recently, the reconstruction of multi-dimensional phase space, beyond conventional projected two-dimensional representations, has attracted significant interest in the pursuit of high beam brightness. In addition, high-speed pencil beam scanning has become critical in proton therapy for achieving the FLASH effect. These emerging requirements have driven the development of novel TDCs with variable polarization~\cite{Craievich_PRAB2020,Caminal_PRAB2024,Tan_NST2015,Fang_NST2021,Gong_PRAB2024,Gong_PRAB2025,Snively_IPAC2023}.

The X-band polarizable TDC developed by Paul Scherrer Institute, European Organization for Nuclear Research, and Deutsches Elektronen-Synchrotron adopts fully symmetric deflecting cells together with a mode launcher capable of exciting arbitrary polarization by adjusting the phase shift between two RF inputs~\cite{Craievich_PRAB2020,Caminal_PRAB2024}. It was proposed for high-dimensional phase space studies~\cite{Marx_NIMA2018,Marx_SR2019,Jaster-Merz_PRAB2024}, and has been successfully applied to the reconstruction of three-dimensional bunch distributions~\cite{Marchetti_SR2021} and five-dimensional phase space~\cite{Jaster-Merz_PRR2025}. A key technical challenge of this approach lies in the stringent tolerances required for machining and brazing, as any fabrication imperfection or tuning deformation may break the axial symmetry and lead to polarization errors. Although the average polarization direction can be corrected by adjusting the two RF inputs based on beam-based polarization measurements, variations of the polarization direction along the structure cannot be fully compensated and result in a loss of the effective deflecting voltage~\cite{Marx_SR2019}.

The dual-mode polarizable TDC developed by Shanghai Institute of Applied Physics and Shanghai Advanced Research Institute, Chinese Academy of Sciences employs elliptical cells that simultaneously support an S-band $HEM_{11}$ vertical deflecting mode and a harmonic C-band $HEM_{12}$ horizontal deflecting mode~\cite{Tan_NST2015,Fang_NST2021,Gong_PRAB2024,Gong_PRAB2025}. The polarization can therefore be rapidly varied by independently adjusting the two RF power sources, enabling high-speed pencil beam scanning for proton therapy. The design has been optimized using multi-objective algorithms~\cite{Gong_PRAB2024}, and a prototype has been successfully fabricated and tuned~\cite{Gong_PRAB2025}. A practical challenge of this scheme is the requirement for synchronized operation of two independent RF sources at different frequencies.

Another polarizable TDC for FLASH proton therapy has been proposed by SLAC National Accelerator Laboratory, which utilizes S-band asymmetric cells with orthogonal deflecting directions~\cite{Snively_IPAC2023}. A total of six individually fed cells, five providing vertical polarization and one providing horizontal polarization, are arranged to achieve the required scanning range, with the deflecting kick further enhanced by downstream permanent-magnet quadrupoles. However, the coupling scheme between the TDC structure and the RF power source has not yet been reported, which may present additional challenges for practical implementation and operation.

The Shenzhen Superconducting Soft X-ray Free-Electron Laser (S$^{3}$FEL) is a newly approved high-repetition-rate FEL facility featuring multiple undulator lines operating in the 1–30~nm wavelength range~\cite{Wang_IPAC2023}. The injector mainly consists of a very-high-frequency gun~\cite{Zheng_PRAB2023,Wang_PRAB2025}, a two-cell normal-conducting buncher~\cite{Gao_NIMA2024}, a short single-cavity cryomodule, and a standard TESLA eight-cavity cryomodule~\cite{Posen_PRAB2022,Pan_PRAB2024,Chen_NST2025}. It is designed to deliver a 100~MeV beam at a repetition rate of 1~MHz, and its performance strongly influences the lasing quality. An S-band polarizable TDC is therefore planned at the low-repetition-rate diagnostic beamline at the end of the injector for multi-dimensional phase space measurements. This TDC requires high engineering feasibility based on domestic machining capabilities, operation with a single RF power source, and a reliable feeding scheme. 

Table~\ref{tab_design_requirements} lists the key design parameters. The frequency is chosen for synchronization with the L-band 1300.00~MHz superconducting accelerating cavities in S$^{3}$FEL~\cite{Zhu_JI2025}. A 10~MW klystron is selected as the RF power source and the available input RF power to the TDC is set to 7~MW considering waveguide losses and operational margin. The 300~pC operating condition requires the highest deflecting voltage. Under this condition, the bunch length at the end of the injector is 2~ps and a time resolution of 40~fs is therefore required. Given the normalized emittance of 1~mm$\cdot$mrad, root-mean-square beam size at the TDC center of 0.17~mm, and phase advance from the TDC center to the diagnostic screen of 90$^{\circ}$, the deflecting voltage is calculated to be 4~MV~\cite{Shi_Thesis}. The minimal beam aperture is chosen for adequate clearance under various operating conditions and the full length is limited by available beamline space.

\begin{table}[!htb]
	\centering
	\caption{Key design parameters of the S-band polarizable TDC.}
	\label{tab_design_requirements}
	\begin{ruledtabular}
		\begin{tabular}{c c}
			Parameter&Value\\
			\hline
			Frequency &2997.22~MHz\\
			Input RF power &$\leq$7~MW\\
			Deflecting voltage &$\geq$4~MV\\
			Beam aperture &$\geq \Phi$15~mm\\
			Full length &$\leq$600~mm\\
		\end{tabular}
	\end{ruledtabular}
\end{table}

To meet these requirements, we propose a new type of polarizable TDC consisting of two alternating but isolated chains, each containing asymmetric cells that support horizontally or vertically polarized $TM_{11}$-like modes at the same frequency~\cite{Shao_IPAC2023,Huang_IBIC2024}. The racetrack-shaped cells can be tuned after brazing, thereby relaxing the machining tolerances. The standing-wave cells are individually fed using a parallel-coupled scheme as applied in high-gradient accelerating structures, which provides considerable flexibility in geometry optimization~\cite{Tantawi_PRAB2020,Nasr_PRAB2021,Jiang_PRAB2021,Gu_PRAB2025,Ericson_NIMA2023,Elahi_RDTM2025}. By adjusting the amplitude and phase of the RF input power delivered to the two chains via a power divider and a phase shifter, variable polarization can be achieved with a single RF power source. In addition, the use of high-shunt-impedance cells improves the deflecting voltage and reduces the required longitudinal space in the beamline.

It should be noted that two separate TDCs with orthogonal fixed polarizations can also achieve arbitrary polarization using independently controlled RF inputs. However, such a configuration would require additional beamline space for the beam pipes of the individual structures, as well as bellows and other necessary components between them. More importantly, the transfer matrix of this configuration contains additional correlation terms arising from the spatial separation of the two deflecting centers. Although multi-dimensional phase-space reconstruction may still be possible by incorporating these additional correlations into a more general reconstruction algorithm, this would increase the reconstruction complexity and may introduce additional sensitivity to measurement and model errors.

Based on this compact concept, we have completed the electromagnetic and mechanical design of two S-band polarizable TDC prototypes. The first one is a shorter structure with eight deflecting cells operating at 2997.22~MHz. It is intended to demonstrate the fabrication and tuning technologies. The polarizable TDC to be used in S$^{3}$FEL will follow the design of this prototype to meet the required parameters listed in Table~\ref{tab_design_requirements}. The second one is a longer structure with sixteen deflecting cells operating at 2856.00~MHz, designed for proof-of-principle experiments at the Dalian Coherent Light Source~\cite{Sun_NIMA2024,Li_PRAB2025}. We further present a comprehensive design of the TDC system, including key waveguide components such as the variable power divider and the phase shifter. As the design procedures are similar, this manuscript focuses on the shorter structure.

This manuscript is organized as follows. Section~\ref{sec.II} describes the working principle of the proposed polarizable TDC. Section~\ref{sec.III} outlines the design of the deflecting cells. Section~\ref{sec.IV} presents the design of the parallel-coupled waveguide network. Sections~\ref{sec.V} and~\ref{sec.VI} detail the electromagnetic design and beam dynamics analysis of the TDC structure assembly, respectively. Section~\ref{sec.VII} addresses the mechanical considerations. Section~\ref{sec.VIII} describes the TDC system and the auxiliary waveguide components. Finally, Section~\ref{sec.IX} concludes the study with a summary of the key design results and directions for future work.

\section{Working principle}\label{sec.II}
This section discusses the key working principles of the proposed variable TDC, including polarization control and synchronization between the electron beam and the RF phase.

\subsection{Polarization control}\label{sec.II.A}
\begin{figure}[!htb]
	\centering
	\includegraphics*[width=1\columnwidth]{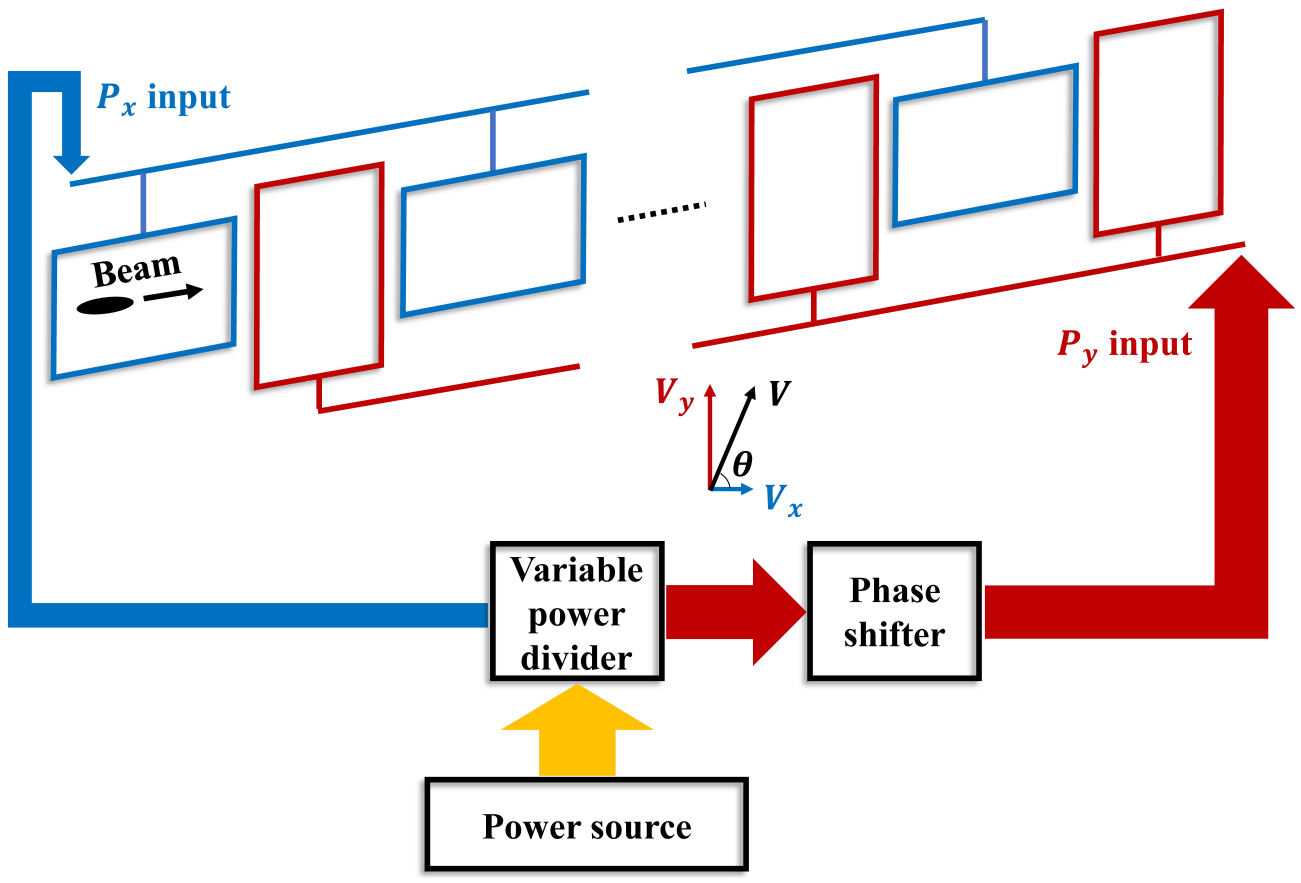}
	\caption{Schematic layout of the polarizable TDC system and the auxiliary waveguide components.}
	\label{fig_schematic_layout}
\end{figure}

The schematic layout of the proposed polarizable TDC together with the auxiliary waveguide components is illustrated in Fig.~\ref{fig_schematic_layout}.

The TDC consists of two chains of deflecting cells operating at the same frequency. The cells share the same RF design and are orthogonally oriented, providing alternating horizontal and vertical polarizations. The cells are individually fed using a parallel-coupled scheme, which allows greater flexibility in geometry optimization and enables high shunt impedance by alleviating the limitations imposed by cell-to-cell coupling in conventional feeding approaches. Each deflecting cell is designed as the race-track shape with large frequency separation between the working mode and the degenerated mode. This feature mitigates the impact of fabrication imperfections and tuning deformation on polarization errors, and reduces the coupling between the two deflecting chains.

The RF power from the source is delivered to the two input ports through a variable power divider and a phase shifter. The variable power divider controls the polarization $\theta$ as
\begin{equation}
	\theta=atan2(V_y, V_x)=atan2(\sqrt{P_y}, \sqrt{P_x}),
\end{equation}
where $V_x$ and $V_y$ respectively represent the horizontal and vertical deflecting voltage, and $P_x$ and $P_y$ denote the corresponding input power to the two chains. 

The phase shifter is used to control the relative phase between the two chains, ensuring that the electron beam traverses both chains at the zero-crossing phase for diagnostic applications. The composite deflecting voltage $V_{def}$ can be expressed as
\begin{equation}
	V_{def}=\sqrt{V_{x}^{2}+V_{y}^{2}}\propto \sqrt{P_{x}+P_{y}}=\sqrt{P_{in}},
\end{equation}
where $P_{in}$ is the total input power from the RF power source.

\subsection{Synchronization between beam and RF}\label{sec.II.B}
\begin{figure}[!htb]
	\centering
	\includegraphics*[width=1\columnwidth]{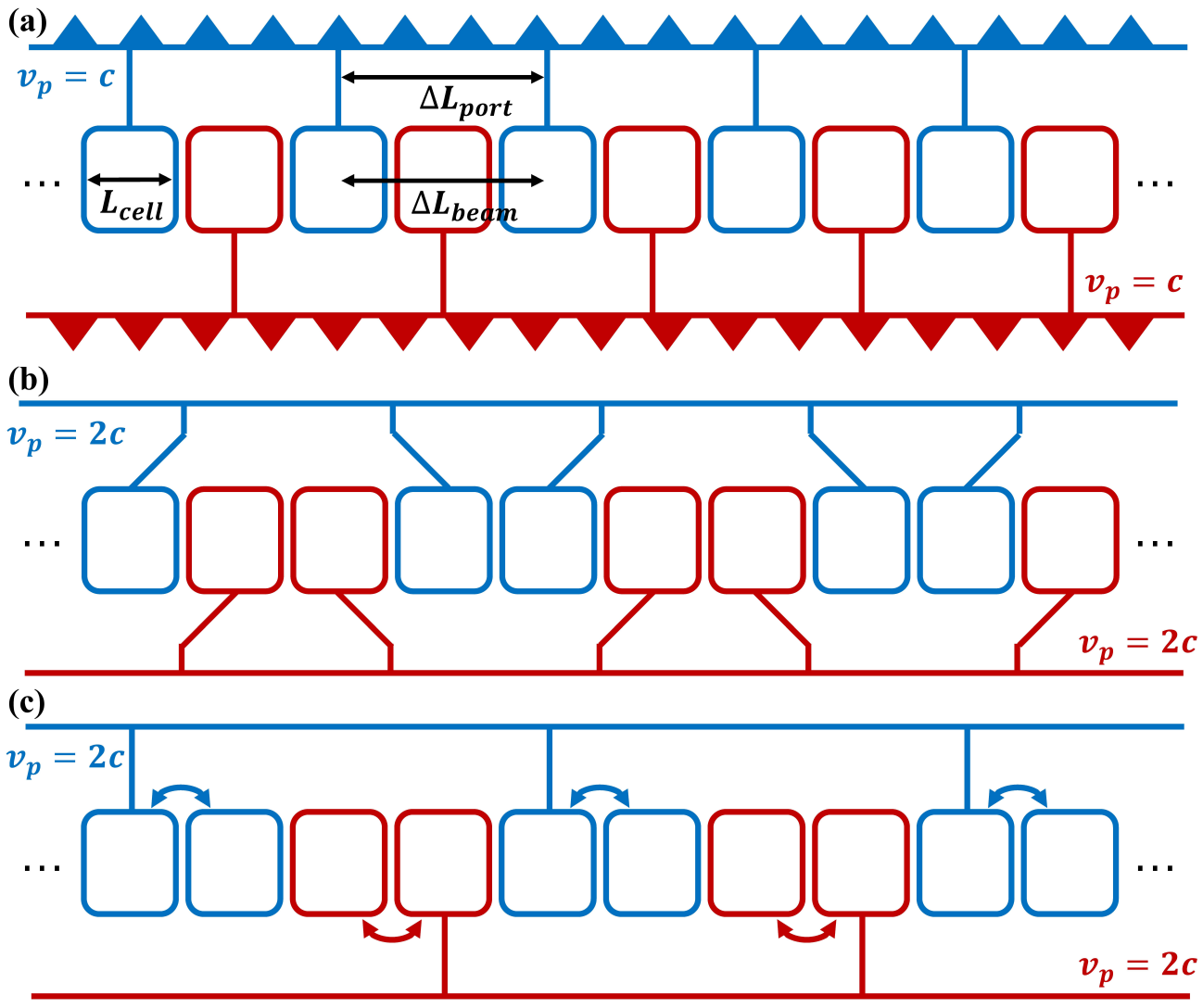}
	\caption{Configurations of deflecting cells and parallel-coupled waveguides. The blue and red cells represent horizontal and vertical polarization, respectively. (a) Stand-alone cells with slow-wave waveguides. (b) Paired cells with fast-wave waveguides. (c) Coupled cells with fast-wave waveguides.}
	\label{fig_syn_consideration}
\end{figure}

A critical design consideration of the proposed polarizable TDC is the synchronization between the ultra-relativistic electron beam and the RF phase in the parallel-coupled waveguides. Three configurations have been studied, including stand-alone cells with slow-wave waveguides, paired cells with fast-wave waveguides, and coupled cells with fast-wave waveguides, as illustrated in Fig.~\ref{fig_syn_consideration}.

To achieve synchronization between the ultra-relativistic electron beam and the RF phase, the structure should to be designed to satisfy
\begin{equation}
	\label{eq_syn}
	\frac{\bigtriangleup L_{port}}{v_p}+N\times T_{RF}=\frac{\bigtriangleup L_{beam}}{c},
\end{equation}
where $\bigtriangleup L_{port}$ denotes the distance between neighboring input ports on the same parallel-coupled waveguide, and $\bigtriangleup L_{beam}$ denotes the center-to-center distance between the corresponding deflecting cells. Here, $v_p$ is the phase velocity in the waveguide, $c$ is the speed of light, $T_{RF}$ is the RF period, and $N$ is an integer.

The cells are designed to operate in the $\pi$-mode with 180$^{\circ}$ phase advance to maximize the transverse shunt impedance. Therefore, the length of a single deflecting cell $L_{cell}$ follows
\begin{equation}
	L_{cell}=\frac{c \times T_{RF}}{2}.
\end{equation}

The configuration of stand-alone cells with slow-wave waveguides has been applied in parallel-coupled structures developed by Tsinghua University~\cite{Jiang_PRAB2021,Gu_PRAB2025}. In this configuration, the cells are isolated from each other and alternately fed by two waveguides. For $\bigtriangleup L_{port}=\bigtriangleup L_{beam}=2L_{cell}$, $v_p$ should be equal to $c$ to satisfy the synchronization condition in Eq.~\eqref{eq_syn} with $N=0$. Therefore, slow-wave waveguides with corrugations are required.

The configuration of paired cells with fast-wave waveguides has been applied in parallel-coupled structures developed by SLAC National Accelerator Laboratory~\cite{Tantawi_PRAB2020,Nasr_PRAB2021} and Institute of High Energy Physics, Chinese Academy of Sciences~\cite{Elahi_RDTM2025}. In this configuration, the cells remain isolated, but the feeding scheme differs from that in the first configuration. For a group of four neighboring cells, the first two and the last two cells are separately fed by two waveguides through segmented coupling sections. Therefore, $\bigtriangleup L_{port}=2L_{cell}$ and $\bigtriangleup L_{beam}=3L_{cell}$, and $v_p$ can be set to $2c$ to satisfy the synchronization condition in Eq.~\eqref{eq_syn} with $N=1$. As a result, fast-wave waveguides with simple geometries can be adopted.

The configuration of coupled cells with fast-wave waveguides is a novel scheme proposed in this study. In this configuration, two neighboring cells are coupled through the beam aperture and form a deflecting unit with a single RF input port. The deflecting units are then alternately fed by two waveguides through straight coupling sections. Therefore, $\bigtriangleup L_{port}=4L_{cell}$ and $\bigtriangleup L_{beam}=4L_{cell}$, and $v_p$ can be set to $2c$ to satisfy the synchronization condition in Eq.~\eqref{eq_syn} with $N=1$. The parallel-coupled waveguides can be designed similarly to that in the second configuration.

Parallel-coupled accelerating structures can be fabricated using the two-halves technology~\cite{Zha_PRAB2017,Argyropoulos_PRAB2018,Peng_NST2021}, in which multiple cells and waveguides are milled as a single part. However, this fabrication method is not suitable for the proposed parallel-coupled deflecting structure, since any gap or discontinuity between the two halves would significantly reduce the quality factor by interrupting the surface current in the $TM_{11}$-like modes. A reduced quality factor would in turn lower the deflecting voltage since the cells operate in standing-wave mode.

Therefore, the deflecting cells and the parallel-coupled waveguides need to be fabricated separately in the first and second configurations. This is required by the use of the corrugated waveguide in the first configuration (Fig.~\ref{fig_syn_consideration}(a)) and the segmented coupling section in the second configuration (Fig.~\ref{fig_syn_consideration}(b)). It is highly challenging to braze the cells and waveguides at the final stage, as long brazing interfaces extend over the entire structure length.

In the third configuration, however, each cell and its adjacent waveguide sections can be milled as a single disk, benefiting from the straight coupling geometry. The disks can then be stacked and brazed using conventional techniques for accelerating or deflecting structures. This configuration is therefore selected for the proposed polarizable TDC.

\section{Design of the deflecting cells}\label{sec.III}
This section presents the design of the deflecting cells, including the optimization of the deflecting unit and considerations of cell coupling and isolation. RF simulations in this manuscript are performed using CST Microwave Studio~\cite{CST}.

\subsection{Deflecting unit}\label{sec.III.A}
\begin{figure}[!htb]
	\centering
	\includegraphics*[width=0.8\columnwidth]{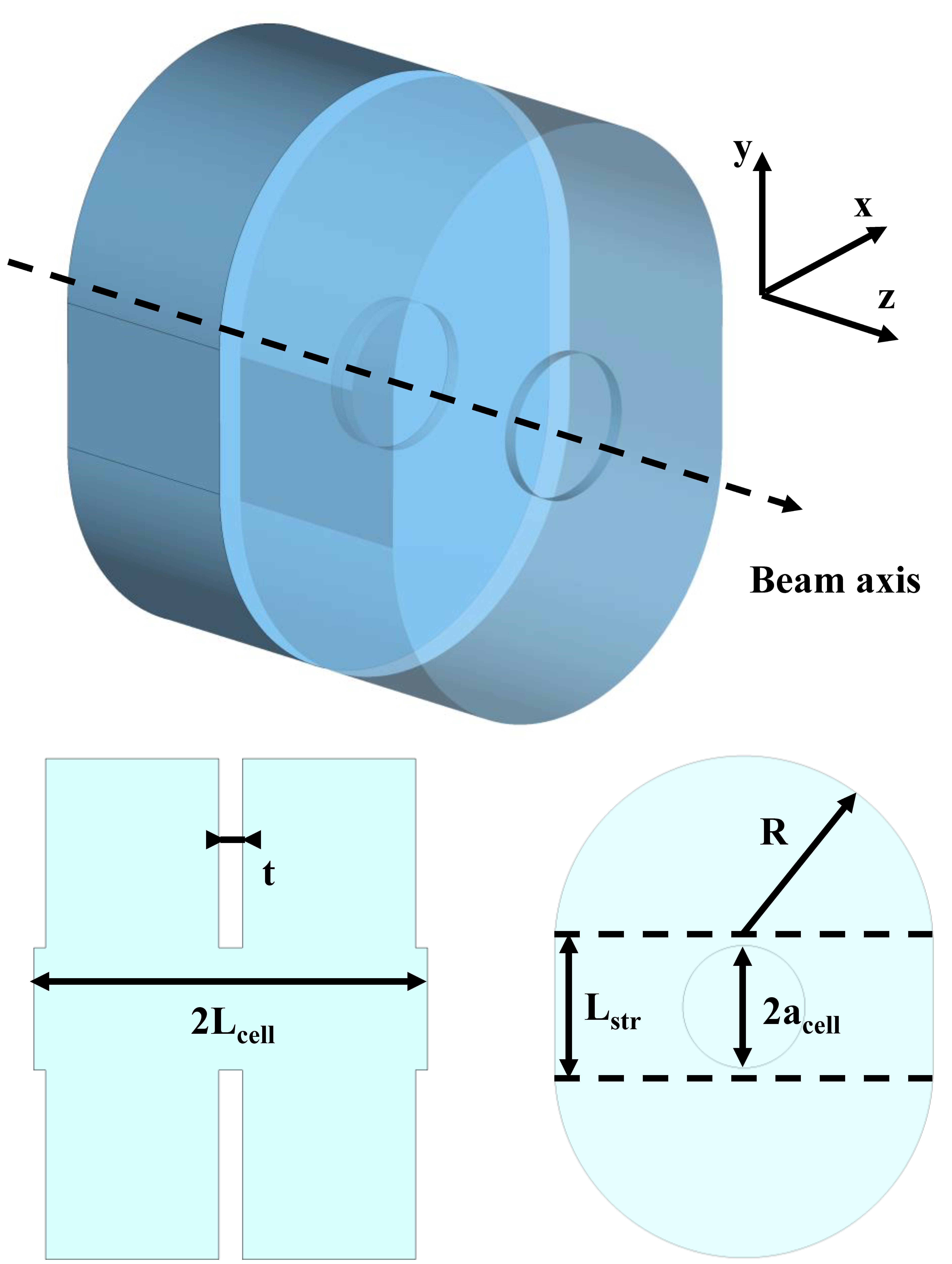}
	\caption{The two-cell deflecting unit and its geometry parameters. Bottom left: cross-sectional view of the central $y-z$ plane. Bottom right: front view.}
	\label{fig_deflecting_unit}
\end{figure}

The geometry of the two-cell deflecting unit is illustrated in Fig.~\ref{fig_deflecting_unit}. The RF properties of the deflecting cell and unit are obtained using the eigenmode solver. The longitudinal boundary condition is set to periodic with a phase shift of $2\pi$.

\begin{figure}[!htb]
	\centering
	\includegraphics*[width=1\columnwidth]{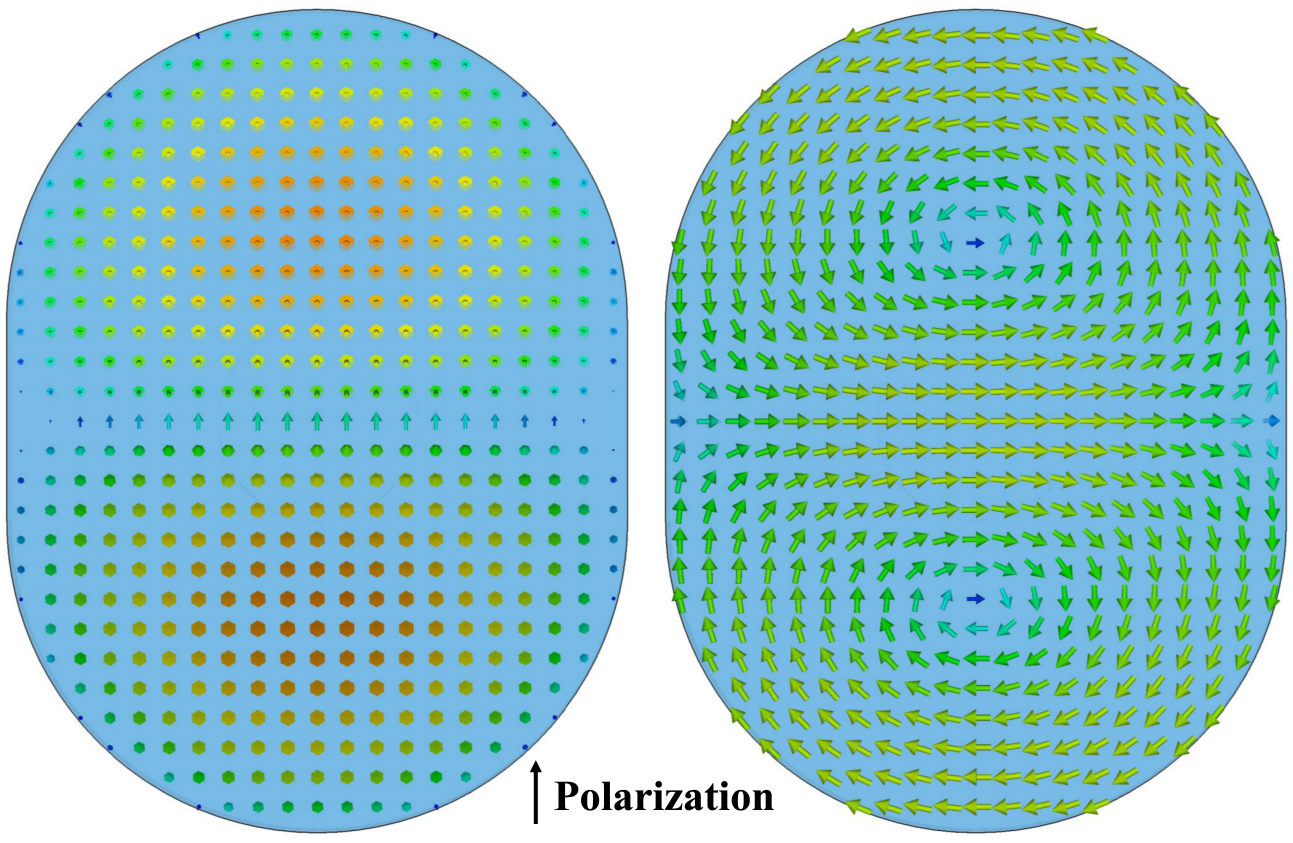}
	\caption{Field distribution of the desired deflecting mode. Left: electric field. Right: magnetic field.}
	\label{fig_single_cell_distribution}
\end{figure}

Figure~\ref{fig_single_cell_distribution} presents the electromagnetic field distribution of the desired deflecting mode. The corresponding polarization is vertical, where a charged bunch traversing on axis is deflected by the $E_y$ and $H_x$ components.

\begin{figure}[!htb]
	\centering
	\includegraphics*[width=0.8\columnwidth]{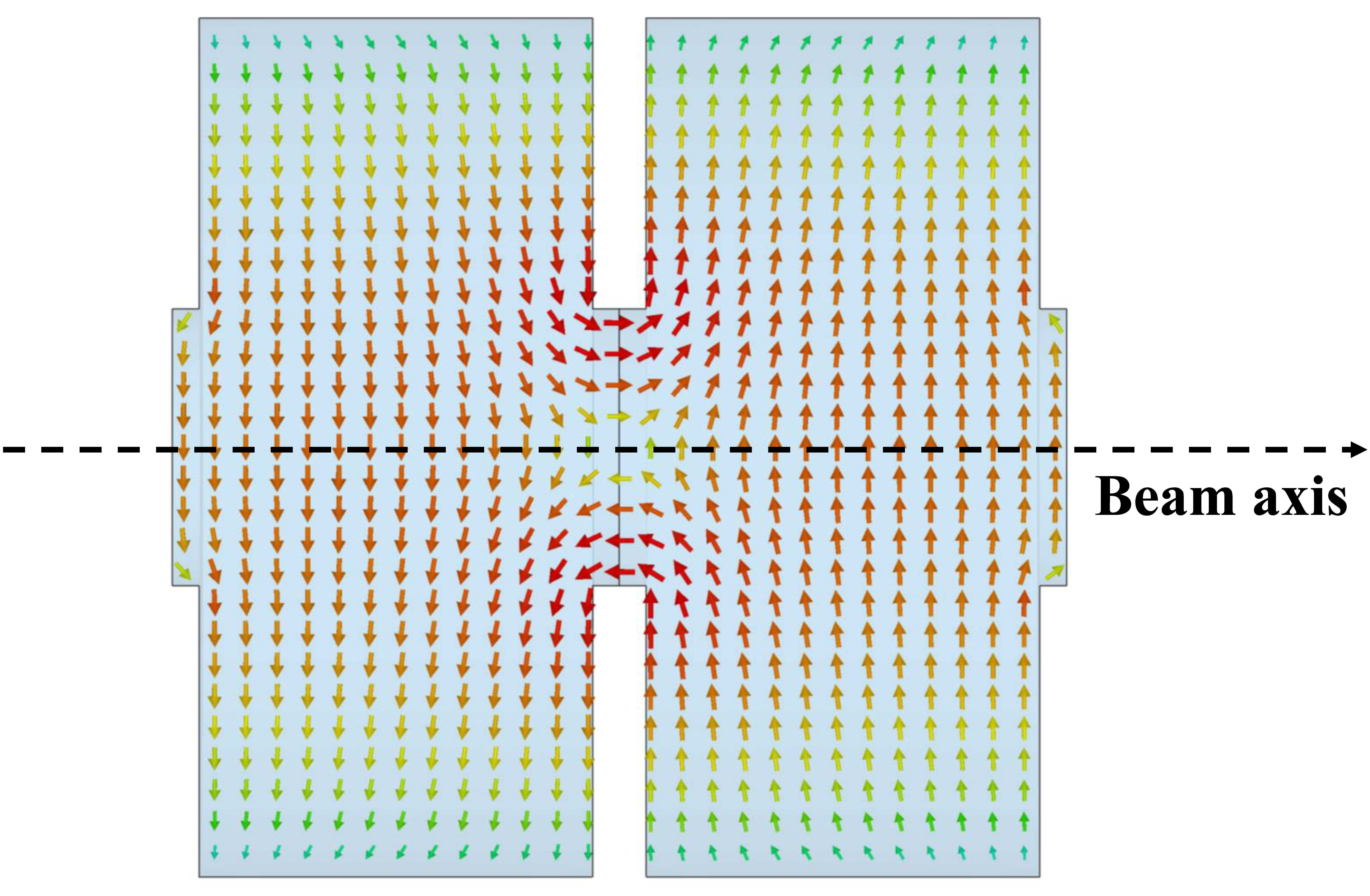}
	\caption{Magnetic field distribution on the central $x-z$ plane.}
	\label{fig_single_unit_mode}
\end{figure}

\begin{figure}[!htb]
	\centering
	\includegraphics*[width=1\columnwidth]{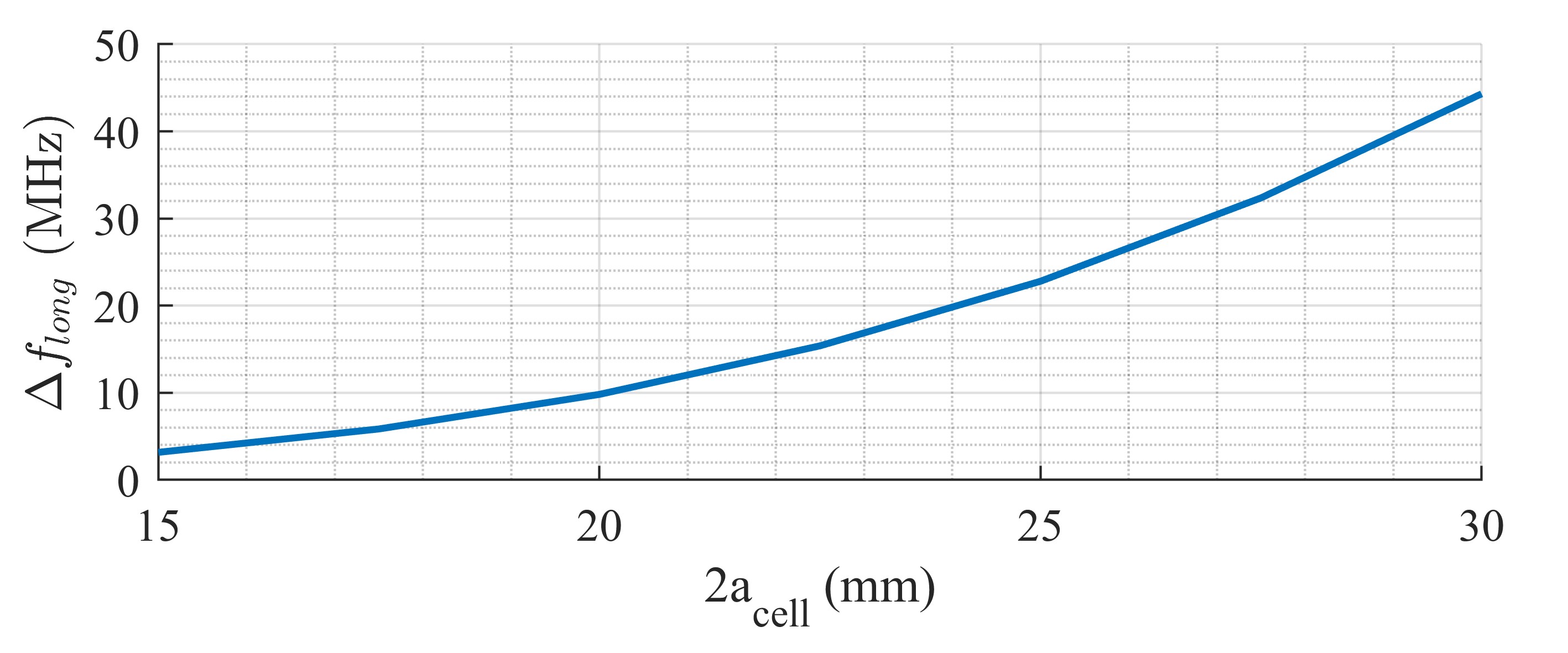}
	\caption{$\bigtriangleup f_{long}$ as a function of the beam aperture. For each data point, the cell radius $R$ is tuned to maintain the $\pi$-mode frequency at 2997.22~MHz.}
	\label{fig_single_unit_mode_separation}
\end{figure}

The two cells are magnetically coupled through the beam aperture and longitudinally operate in the $\pi$-mode, as illustrated in Fig.~\ref{fig_single_unit_mode}. When the iris thickness $t$ is set to 6~mm and the straight section length $L_{str}$ is set to 31~mm, the dependence of the frequency separation between the $0$-mode and the $\pi$-mode, $\bigtriangleup f_{long}$, on the beam aperture between the cells $2a_{cell}$ is illustrated in Fig.~\ref{fig_single_unit_mode_separation}. The value of $2a_{cell}$ is chosen to be 25~mm to ensure sufficient frequency separation, thereby avoiding excitation of the $0$-mode induced by the rising and falling edges of the RF input pulses~\cite{Qian_Thesis}.

In addition to $\bigtriangleup f_{long}$, the frequency separation between the degenerate modes $\bigtriangleup f_{trans}$ and the transverse shunt impedance per unit length $r_{\perp}$ are key parameters for the optimization of the deflecting unit.

$\bigtriangleup f_{trans}$ is defined as
\begin{equation}
	\bigtriangleup f_{trans}=f_{def}-f_{deg},
\end{equation}
where $f_{def}$ and $f_{deg}$ denote the frequencies of the deflecting mode and the degenerate mode, respectively. A larger $\bigtriangleup f_{trans}$ reduces the sensitivity to polarization errors caused by fabrication imperfections and tuning deformation.

In conventional TDCs, the ratio $\bigtriangleup f_{trans}/f_{def}$ is typically on the order of 0.5-20\%, depending on the method used to separate the degenerate modes~\cite{Shi_Thesis,Tan_Thesis,Alesini_NIMA2006,Zhang_CPC2008,Shi_NIMA2009,Belomestnykh_NIMA2010,Dolgashev_PRAB2014,Craievich_IEEE2015,Ego_NIMA2015,Woolley_PRAB2020,Lin_NST2021}. In this study, the target value of $\bigtriangleup f_{trans}/f_{def}$ is set to be greater than 10\%, which also helps reduce cell-to-cell coupling between orthogonal deflecting units. The cells are therefore designed with a racetrack geometry to achieve a large $\bigtriangleup f_{trans}$.

$r_{\perp}$ is defined as
\begin{widetext}
\begin{equation}
	\label{eq_r_perp}
	r_{\perp}=\frac{\{ \max \limits_{\phi} \{ \int _{0}^{2L_{cell}} [E_y(z)\cos (2\pi f_{def}z/c+\phi)+c\mu H_x(z)\sin (2\pi f_{def}z/c+\phi)]dz\} \}^2}{2L_{cell}P_{unit}},
\end{equation}
\end{widetext}
where $E_y(z)$ and $H_x(z)$ are respectively the electric and magnetic field along the beam axis, $\phi$ is the injection phase when electron beam enters the deflecting unit, $P_{unit}$ is the power dissipation of the two-cell unit, and $\mu$ is the vacuum permeability. 

$r_{\perp}$ determines the deflecting voltage of the unit $V_{def,unit}$ as
\begin{equation}
	\begin{aligned}
		V_{def,unit}&=\sqrt{2r_{\perp}L_{cell}P_{unit}}\\
		&=\sqrt{2(r_{\perp}/Q_0)Q_0L_{cell}P_{unit}},
	\end{aligned}
\end{equation}
where $Q_0$ is the quality factor and $r_{\perp}/Q_0$ is the loss-independent normalized shunt impedance.

\begin{figure}[!htb]
	\centering
	\includegraphics*[width=1\columnwidth]{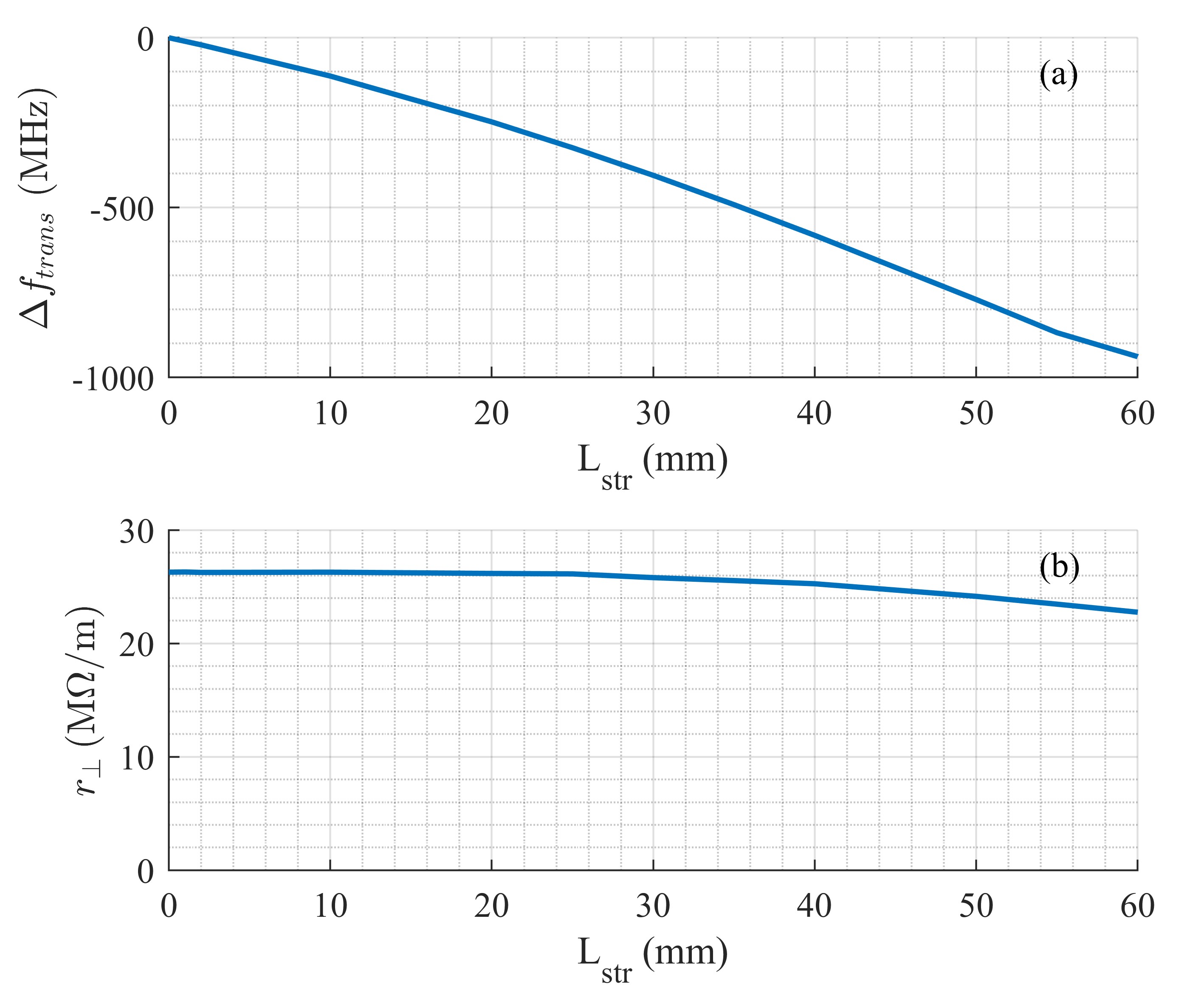}
	\caption{$\bigtriangleup f_{trans}$ (a) and $r_{\perp}$ (b) as a function of $L$. For each data point, the cell radius $R$ is tuned to maintain the $\pi$-mode frequency at 2997.22~MHz.}
	\label{fig_single_unit_RF_properties}
\end{figure}

Figure~\ref{fig_single_unit_RF_properties} presents the dependence of $\bigtriangleup f_{trans}$ and $r_{\perp}$ on $L_{str}$, with $t$ fixed at 6~mm and $2a_{cell}$ fixed at 25~mm. The amplitude of $\bigtriangleup f_{trans}$ increases nearly linearly with $L_{str}$, while $r_{\perp}$ decreases gradually. $L_{str}$ is chosen as 31~mm as a compromise between a large $\bigtriangleup f_{trans}$ of 422.37~MHz and a high $r_{\perp}$ of 25.76~M$\Omega$/m.

The composite deflecting voltage depends on the input power and the number of cells $N_{cell}$, including both horizontal and vertical units. According to the parallel-coupling theory, the input power is equally distributed among the units. When the beam loading effect is negligible, which is a reasonable assumption for beam diagnostic applications with a single bunch, the power dissipation of each horizontally and vertically polarized unit is $4P_x/N_{cell}$ and $4P_y/N_{cell}$, respectively. Therefore, the composite deflecting voltage can be expressed as
\begin{equation}
	\begin{aligned}
		\label{eq_V_def}
		V_{def}&=\sqrt{V_{x}^{2}+V_{y}^{2}}\\
		&=\sqrt{\frac{N_{cell}^2}{16}(V_{def,unit,x}^{2}+V_{def,unit,y}^{2})}\\
	    &=\sqrt{\frac{N_{cell}}{2}r_{\perp}L_{cell}(P_x+P_y)}\\
	    &=\sqrt{\frac{N_{cell}}{2}r_{\perp}L_{cell}P_{in}}\\
	    &=\sqrt{\frac{N_{cell}}{2}(r_{\perp}/Q_0)Q_0L_{cell}P_{in}}.
	\end{aligned}
\end{equation}

\begin{figure}[!htb]
	\centering
	\includegraphics*[width=1\columnwidth]{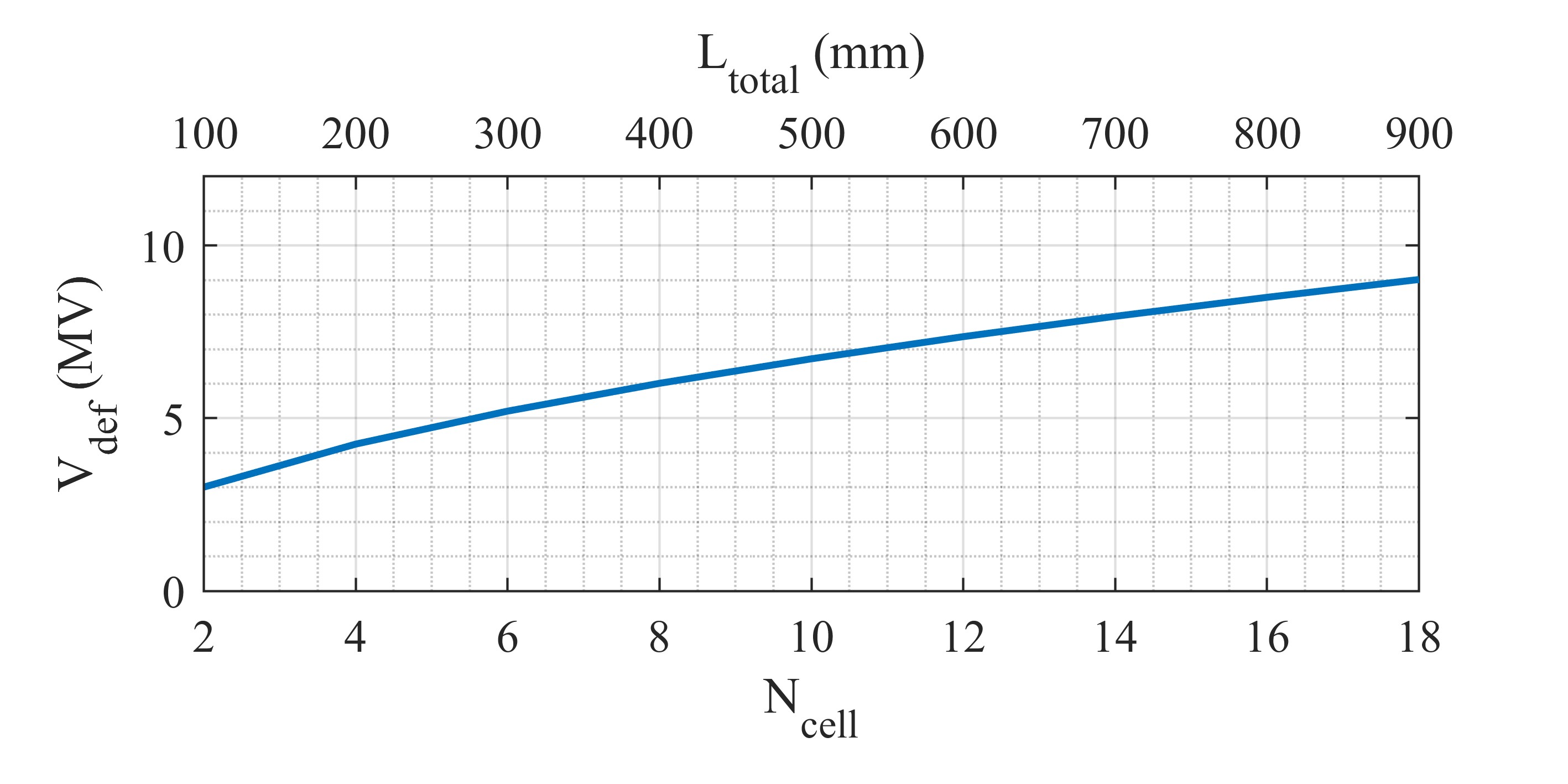}
	\caption{$V_{def}$ as a function of $N_{cell}$ with $P_{in}$ set to 7~MW. $N_{cell}$ should be a multiple of four.}
	\label{fig_single_cell_N}
\end{figure}

Based on the chosen parameters of the deflecting cell, the dependence of $V_{def}$ on $N_{cell}$ when $P_{in}$=7~MW is illustrated in Fig.~\ref{fig_single_cell_N}. According to the diagnostic requirements as listed in Table~\ref{tab_design_requirements}, $N_{cell}$ is chosen to be eight, consisting of two horizontally polarized units and two vertically polarized units. The composite deflecting voltage is $\sim$6~MV and the total length of the deflecting cells $L_{total}$ is $\sim$400~mm.

\subsection{Input power coupling to deflecting units}\label{sec.III.B}
\begin{figure}[!htb]
	\centering
	\includegraphics*[width=0.85\columnwidth]{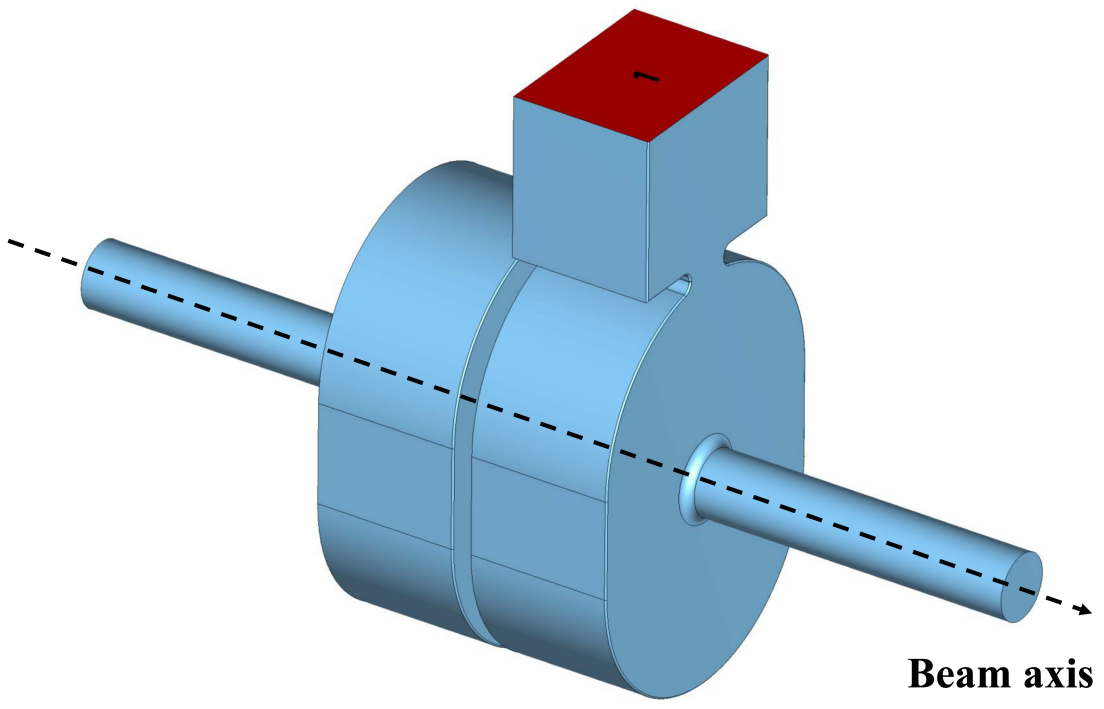}
	\caption{CST simulation model of the two-cell deflecting unit with a single waveguide coupling port.}
	\label{fig_deflecting_unit_port}
\end{figure}

After the initial design of the deflecting unit using the eigenmode solver, the coupling between the units and the waveguides is further designed using frequency domain simulations. The simulation model includes a regular deflecting unit with a coupling slot to the waveguide, as illustrated in Fig.~\ref{fig_deflecting_unit_port}. The narrow-wall height of the waveguide is set to $L_{cell}-t$ to reduce machining difficulty. The broad-wall width is set to match that of the T-junction introduced in Sec.~\ref{sec.IV.B}. Long beam pipes are added at both ends to approximate the condition where deflecting units are fully isolated. Realistic edge rounding is included in the model based on machining considerations.

\begin{figure}[!htb]
	\centering
	\includegraphics*[width=1\columnwidth]{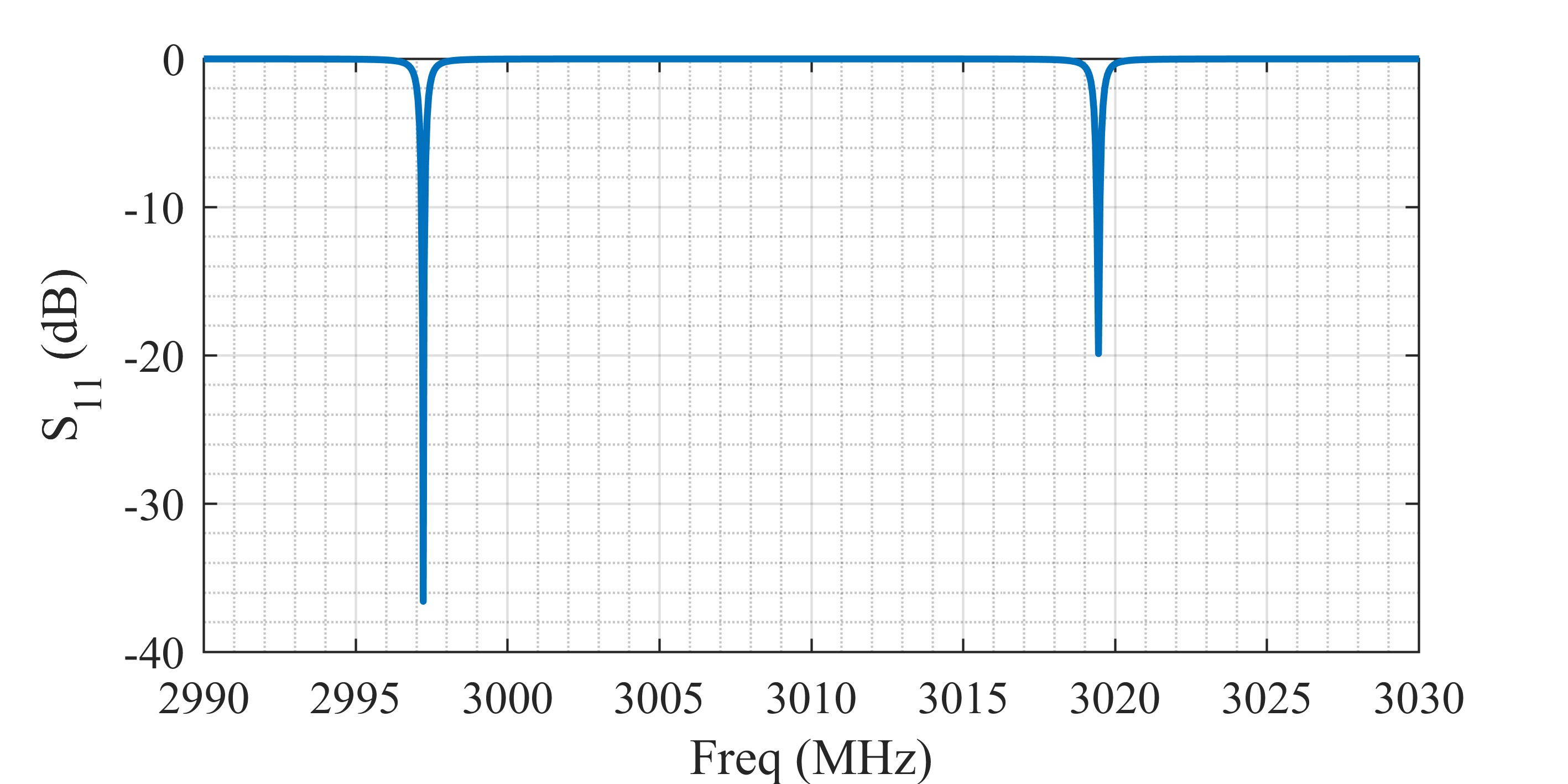}
	\caption{$S_{11}$ of the deflecting unit. The resonances near 2997~MHz and 3019~MHz represent the $\pi$-mode and $0$-mode, respectively.}
	\label{fig_single_unit_S11}
\end{figure}

The coupling slot is optimized to achieve critical coupling at 2997.22~MHz, as illustrated in Fig.~\ref{fig_single_unit_S11}. The frequency separation between the $0$-mode and the $\pi$-mode is $\sim$22~MHz, which is consistent with the eigenmode simulation.

\begin{figure}[!htb]
	\centering
	\includegraphics*[width=1\columnwidth]{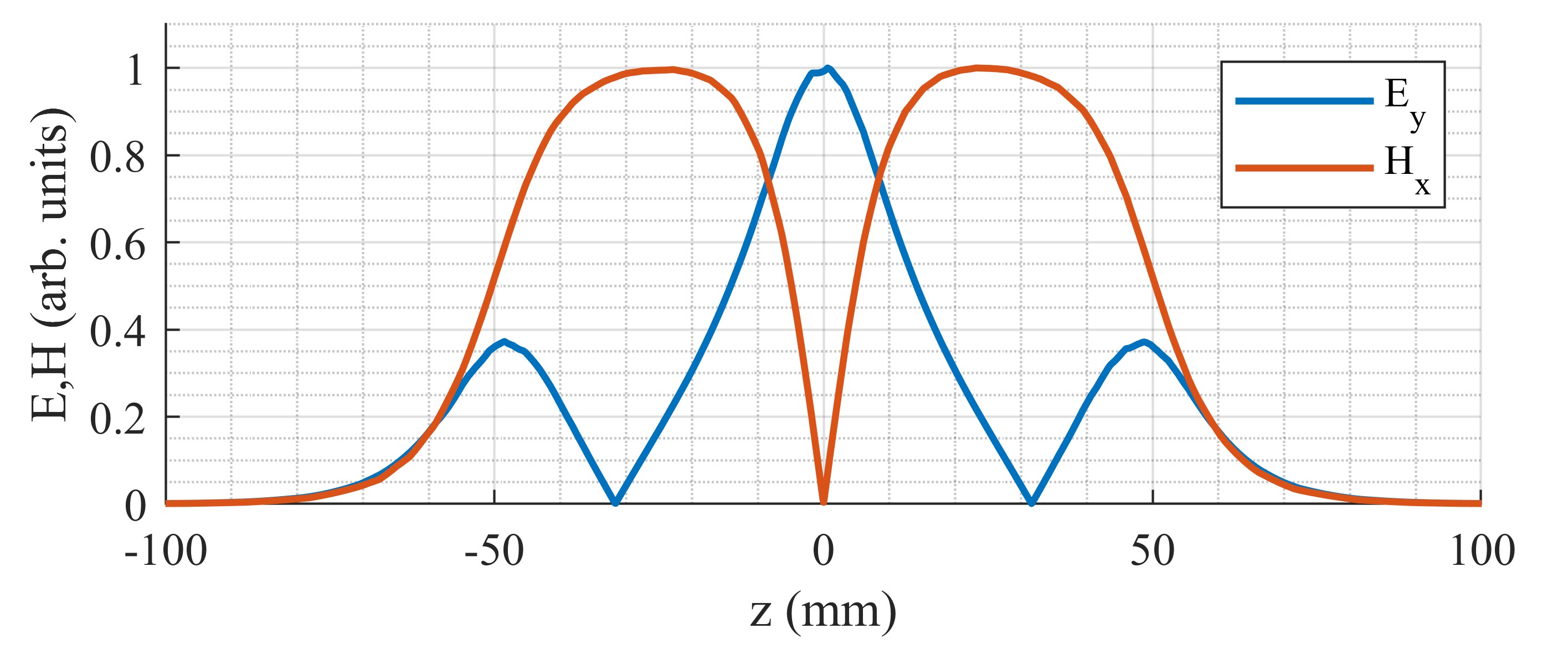}
	\caption{Normalized on-axis field distribution of the $\pi$-mode in the deflecting unit. The model center is located at $z$=0.}
	\label{fig_single_unit_EH}
\end{figure}

The cell radii of the deflecting cells are further tuned to obtain a balanced field distribution between the two cells, as illustrated in Fig.~\ref{fig_single_unit_EH}.

\subsection{Isolation between deflecting units}\label{sec.III.C}
\begin{figure}[!htb]
	\centering
	\includegraphics*[width=1\columnwidth]{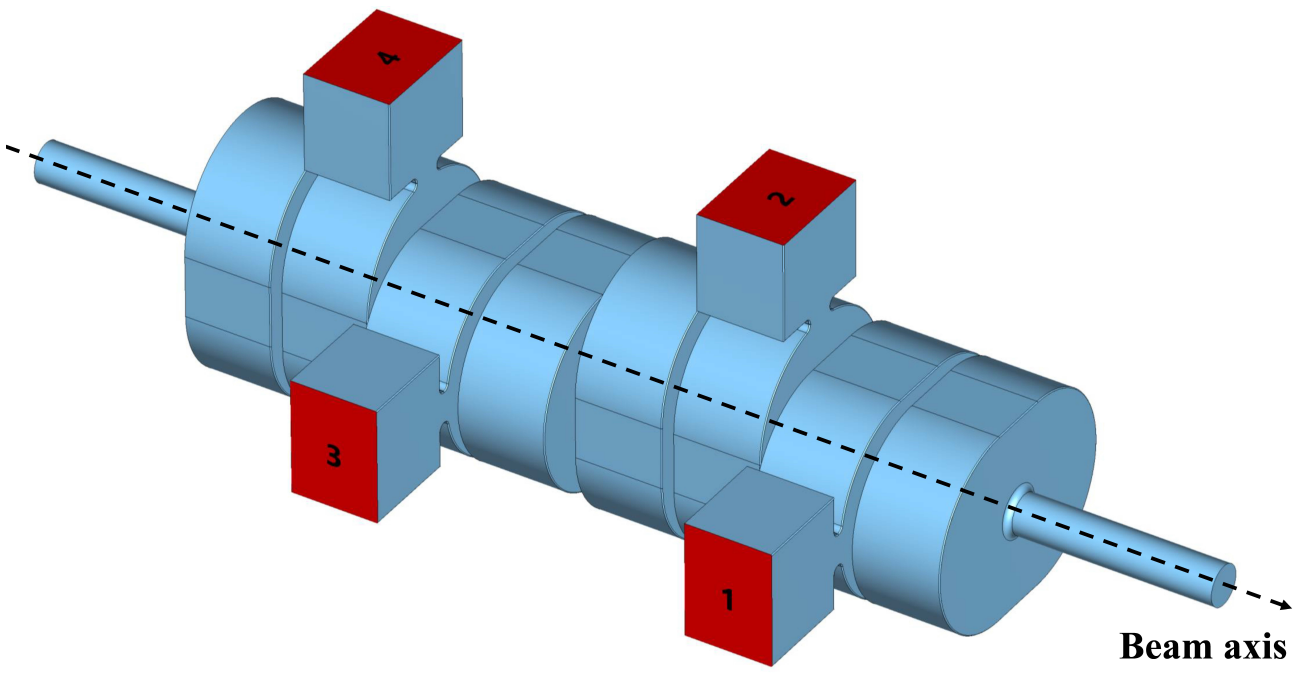}
	\caption{CST simulation model of the deflecting chains with orthogonal deflecting units.}
	\label{fig_deflecting_chain_port}
\end{figure}

The deflecting units are further connected to form the deflecting chains, as illustrated in Fig.~\ref{fig_deflecting_chain_port}. However, the $\pi$-mode frequency obtained from $S_{11}$ of the multi-unit model is $\sim$1.25~MHz lower than the designed value based on the two-cell deflecting unit alone (Fig.~\ref{fig_deflecting_unit_port}). This frequency shift complicates the structure design, since the operating frequency, the coupling to the waveguide, and the field balance must be re-optimized using the full deflecting-chain model, which requires significantly more simulation resources. It also introduces difficulties in practical tuning, as the deflecting units are intended to be tuned individually by detuning neighboring units with on-axis metal probes, while the target frequency is no longer preserved. More importantly, the frequency shift leads to amplitude and phase error in power division of the parallel-coupled waveguide, as discussed in Sec.~\ref{sec.IV}.

The beam aperture between units, denoted as $2a_{unit}$, is varied to investigate the origin of the frequency shift. For each value of $2a_{unit}$, $2a_{cell}$ is fixed at 25~mm to maintain a reasonable $\bigtriangleup f_{long}$. In addition, the coupling slot and cell radii are adjusted to preserve the $\pi$-mode frequency, critical coupling to the waveguide, and balanced field distribution based on the two-cell deflecting unit model. Conventional rounded profile is applied at the irises of $2a_{cell}$ and $2a_{unit}$.

\begin{figure}[!htb]
	\centering
	\includegraphics*[width=1\columnwidth]{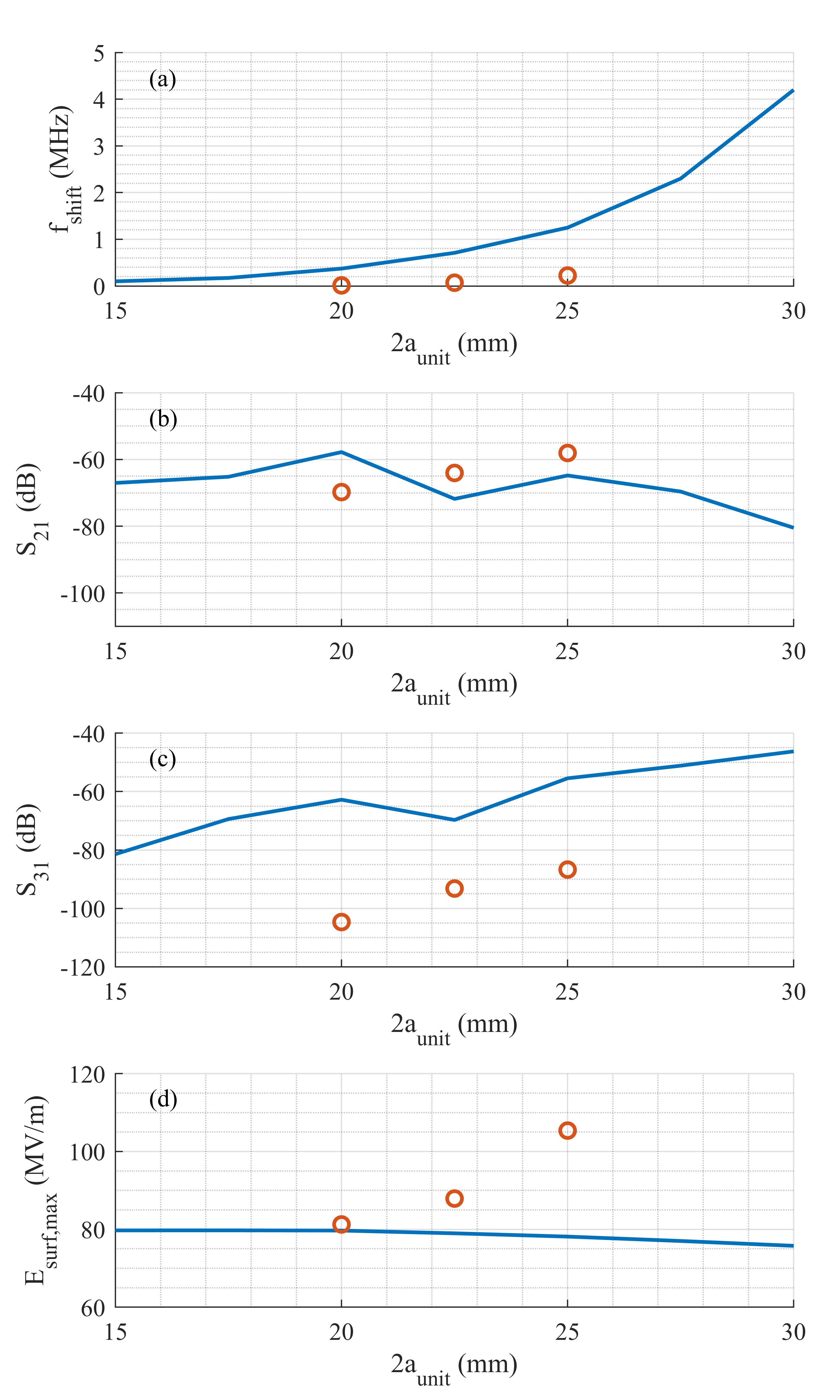}
	\caption{Frequency shift of the $\pi$-mode between the two-cell unit model and the multi-unit model (a), $S_{21}$ (b), and $S_{31}$ (c) at the $\pi$-mode frequency with the multi-unit model as a function of the beam aperture between units. (d) The maximum surface electric field $E_{surf,max}$ with 3.5~MW RF input power to each deflecting unit. When the nose cone is added, the location of $E_{surf,max}$ shifts from the iris between the two cells in a deflecting unit to the nose cone. The circles indicate the results with an additional nose cone at the beam aperture between units.}
	\label{fig_unit_isolation}
\end{figure}

For the multi-unit model, both the frequency shift and $S_{31}$ at the $\pi$-mode frequency increase with $2a_{unit}$, while $S_{21}$ remains low, as illustrated in Fig.~\ref{fig_unit_isolation}. The low $S_{21}$ indicates good isolation between neighboring units with orthogonal polarization due to the large $\bigtriangleup f_{trans}$. In contrast, the dependence of $S_{31}$ on $2a_{unit}$ suggests non-negligible coupling between next-neighboring units with the same polarization.

\begin{figure}[!htb]
	\centering
	\includegraphics*[width=1\columnwidth]{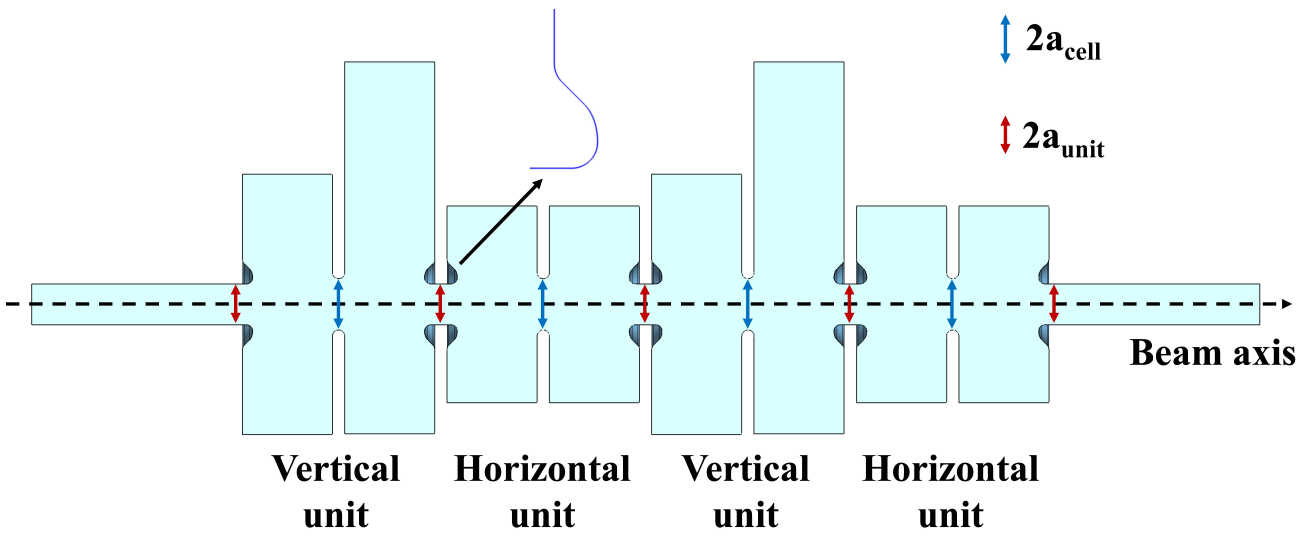}
	\caption{Cross-sectional view of the deflecting chains with nose cones between neighboring deflecting units.}
	\label{fig_chain_aperture}
\end{figure}

To suppress such coupling while maintaining a reasonable aperture size, a nose cone is added to $2a_{unit}$, as illustrated in Fig.~\ref{fig_chain_aperture}. With the nose cone, the units with the same polarization are effectively isolated, as indicated by the significantly reduced $S_{31}$ at the $\pi$-mode frequency. However, the nose cone could significantly increase the maximum surface field for large values of $2a_{unit}$, even after shape optimization with elliptical curvatures, as illustrated in Fig.~\ref{fig_unit_isolation}(d). Therefore, $2a_{unit}$ is set to 20~mm with nearly eliminated frequency shift while avoiding pronounced surface field enhancement.

\subsection{Deflecting chains with nose cones}\label{sec.III.D}

\begin{figure}[!htb]
	\centering
	\includegraphics*[width=1\columnwidth]{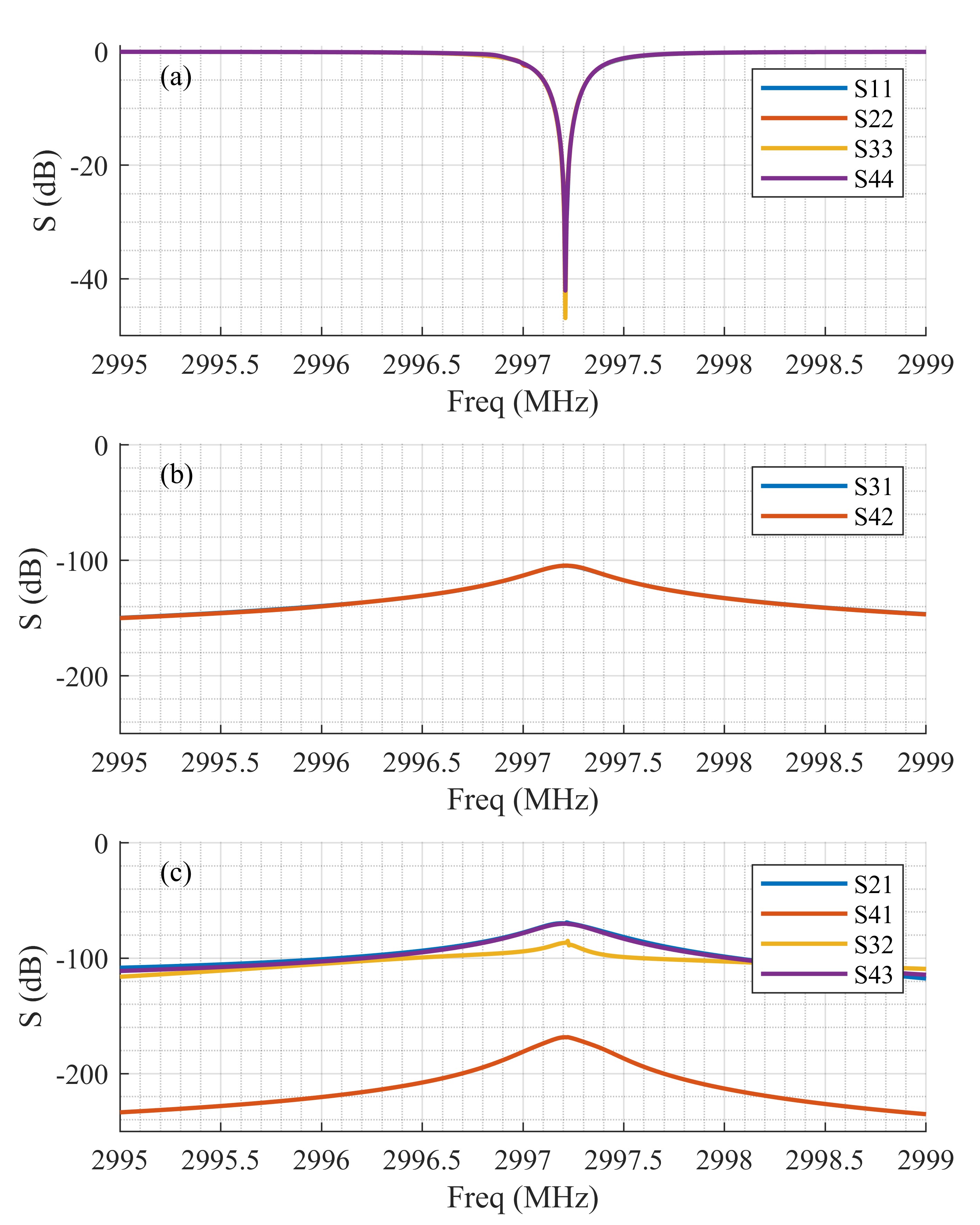}
	\caption{S-parameters of the deflecting chains with nose cones. The ports are defined in Fig.~\ref{fig_deflecting_chain_port}. (a) Reflection coefficient. (b) Transmission coefficient between units with the same polarization. (c) Transmission coefficient between units with the orthogonal polarization.}
	\label{fig_chain_S_narrow}
\end{figure}

The resultant S-parameters of the deflecting chains with nose cones are illustrated in Fig.~\ref{fig_chain_S_narrow}. All four units resonate at the same $\pi$-mode frequency of 2997.22~MHz and are critically coupled to the waveguide. The units are well isolated from each other, with transmission levels below $-60$~dB.

\begin{figure}[!htb]
	\centering
	\includegraphics*[width=1\columnwidth]{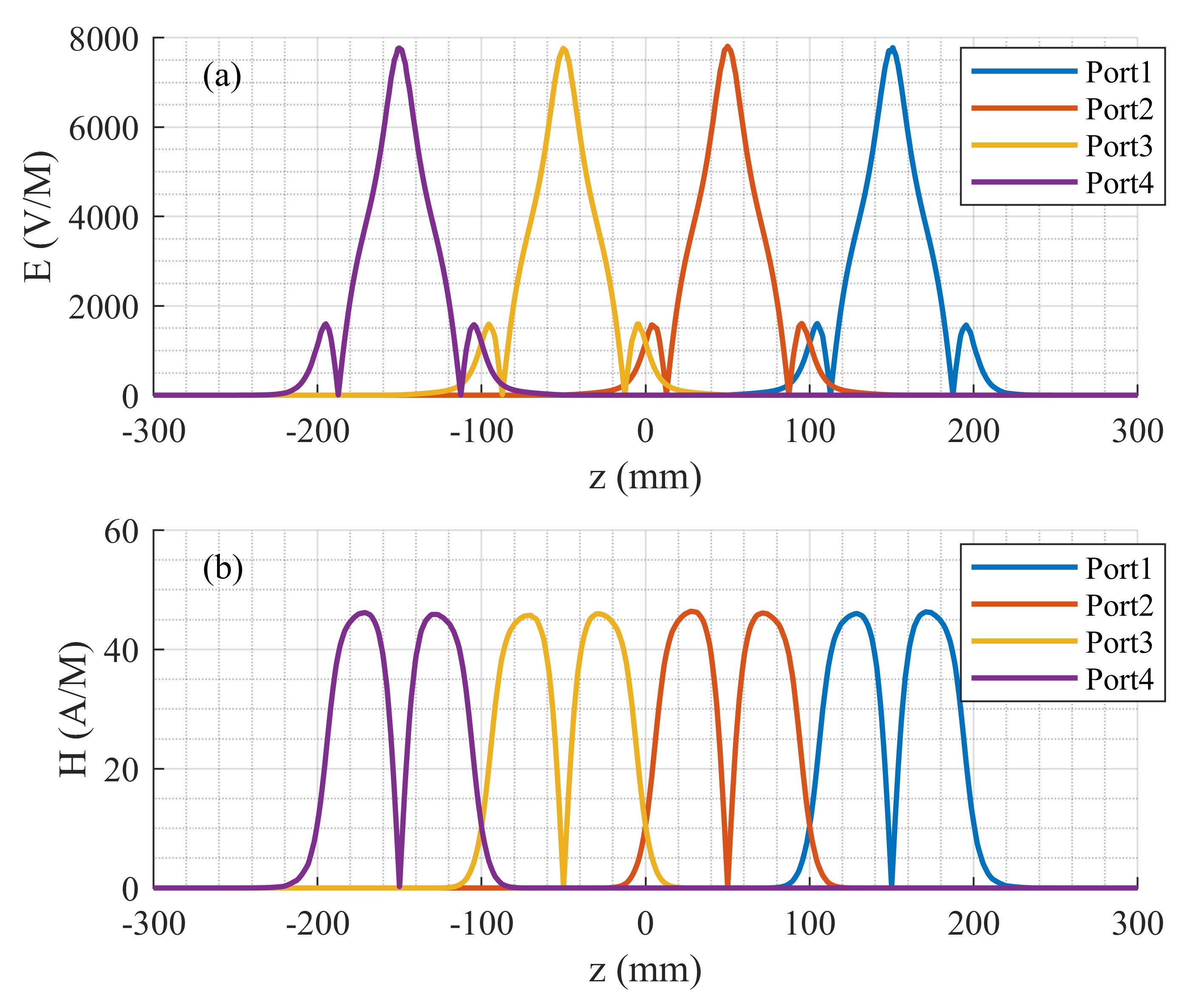}
	\caption{On-axis electric field (a) and magnetic field (b) of the chains. When fed by Port 1\&3 (2\&4), the on-axis field contains $E_x$ ($E_y$) and $H_y$ ($H_x$) components. The input power of each port is 0.5~W.}
	\label{fig_chain_EH}
\end{figure}

The on-axis field distribution when the power is fed from individual ports is illustrated in Fig.~\ref{fig_chain_EH}. The electromagnetic field is effectively excited in the corresponding unit and rapidly decays in the neighboring units, demonstrating strong isolation between units. A balanced field distribution is achieved within each two-cell unit as well as among the four units.

\begin{figure}[!htb]
	\centering
	\includegraphics*[width=0.75\columnwidth]{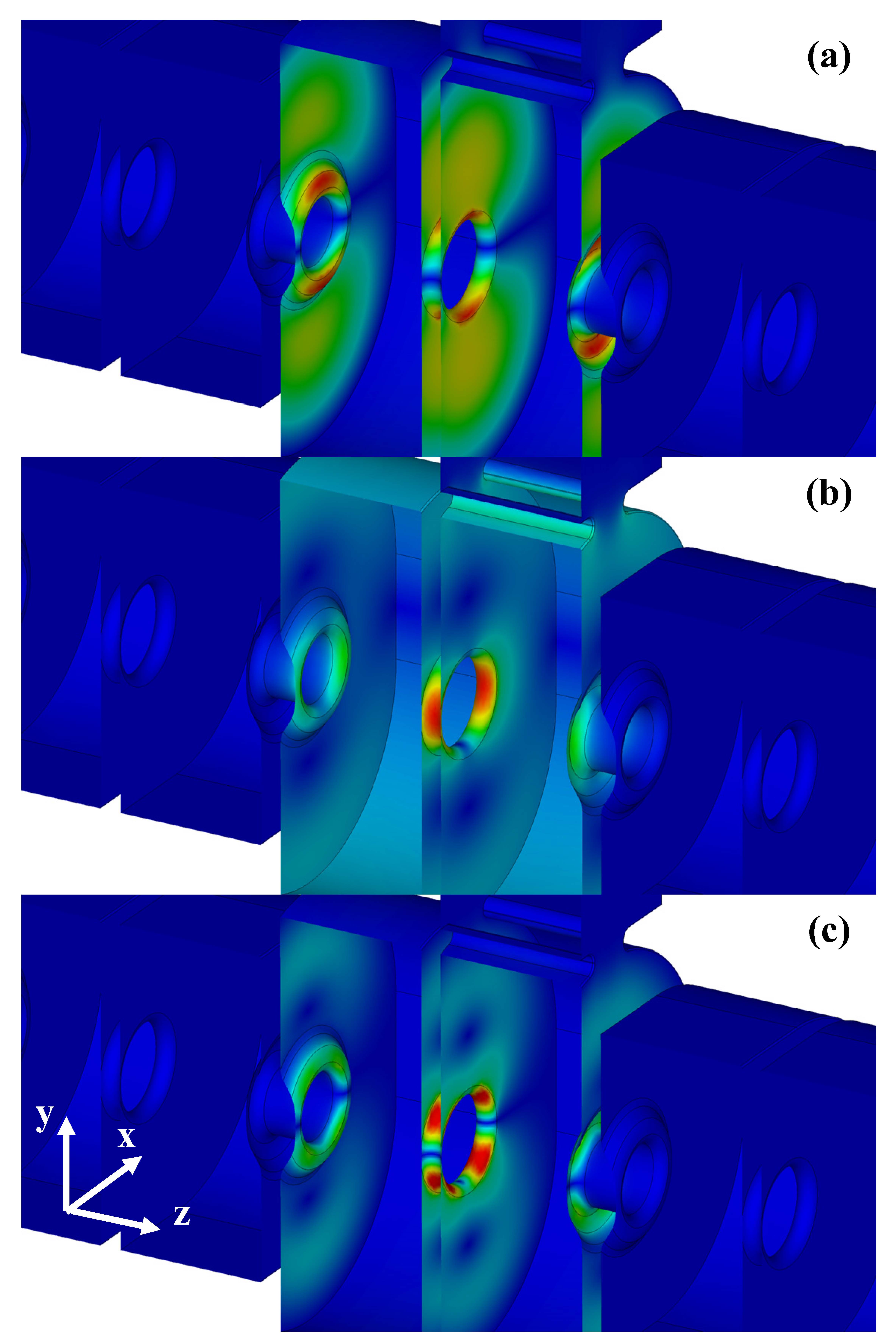}
	\caption{Surface field distribution with input power from Port 2 only. Red and blue regions indicate surface with high and low fields, respectively. (a) Electric field. (b) Magnetic field. (c) Modified Poynting vector.}
	\label{fig_chain_EHSc_3D}
\end{figure}

The surface field distribution when the deflecting chains are only driven by Port 2 is illustrated in Fig.~\ref{fig_chain_EHSc_3D}. $E_{surf,max}$ is located on the nose cone between neighboring units, while the maximum magnetic field $H_{surf,max}$ and the maximum modified Poynting vector $S_{c,max}$~\cite{Grudiev_PRAB2009} are located on the iris between the two cells in the deflecting unit.

Key properties of the deflecting units and the deflecting chains are summarized in Table~\ref{tab_cell_parameters}. The values of $\bigtriangleup f_{long}$ and $r_{\perp}$ are slightly higher than the aforementioned results, due to the introduction of the nose cones between deflecting units. $V_{def}$ is calculated with $P_{in}$=7~MW. $E_{surf,max}$, $H_{surf,max}$, and $S_{c,max}$ are calculated with 3.5~MW RF input power to a single deflecting unit.

\begin{table}[!htb]
	\centering
	\caption{Design results of the TDC structure.}
	\label{tab_cell_parameters}
	\begin{ruledtabular}
		\begin{tabular}{c c}
			Parameter&Value\\
			\hline
			\multicolumn{2}{c}{Deflecting unit}\\
			Number of cells &2\\
			Longitudinal mode &$\pi$-mode\\
			Frequency &2997.22~MHz\\
 			$\bigtriangleup f_{long}$ &28.53~MHz\\
 			$\bigtriangleup f_{trans}$ &420.62~MHz\\
 			$r_{\perp}$ &28.13~M$\Omega$/m\\
 			$Q_{0}$ &18532\\
 			\multicolumn{2}{c}{Deflecting chains}\\
 			Number of units &4 (2 horizontal + 2 vertical)\\
 			Total length &400.09~mm (beam pipe not included)\\
 			$V_{def}$ &6.28~MV\\
 			$E_{surface,max}$ &83.21~MV/m\\
 			$H_{surface,max}$ &456.05~kA/m\\
 			$S_{c,max}$ &2.76~MW/mm$^2$\\
 			\multicolumn{2}{c}{TDC assembly}\\
 			$r_{\perp, TDC}$ &27.96~M$\Omega$/m\\
 			$Q_{0, TDC}$ &18481\\
 			$V_{def, TDC}$ &6.26~MV\\
 			$E_{surface,max}$ &81.74~MV/m\\
 			$H_{surface,max}$ &451.35~kA/m\\
 			$S_{c,max}$ &2.72~MW/mm$^2$\\
		\end{tabular}
	\end{ruledtabular}
\end{table}

\section{Design of the parallel-coupled waveguide}\label{sec.IV}
\begin{figure}[!htb]
	\centering
	\includegraphics*[width=0.8\columnwidth]{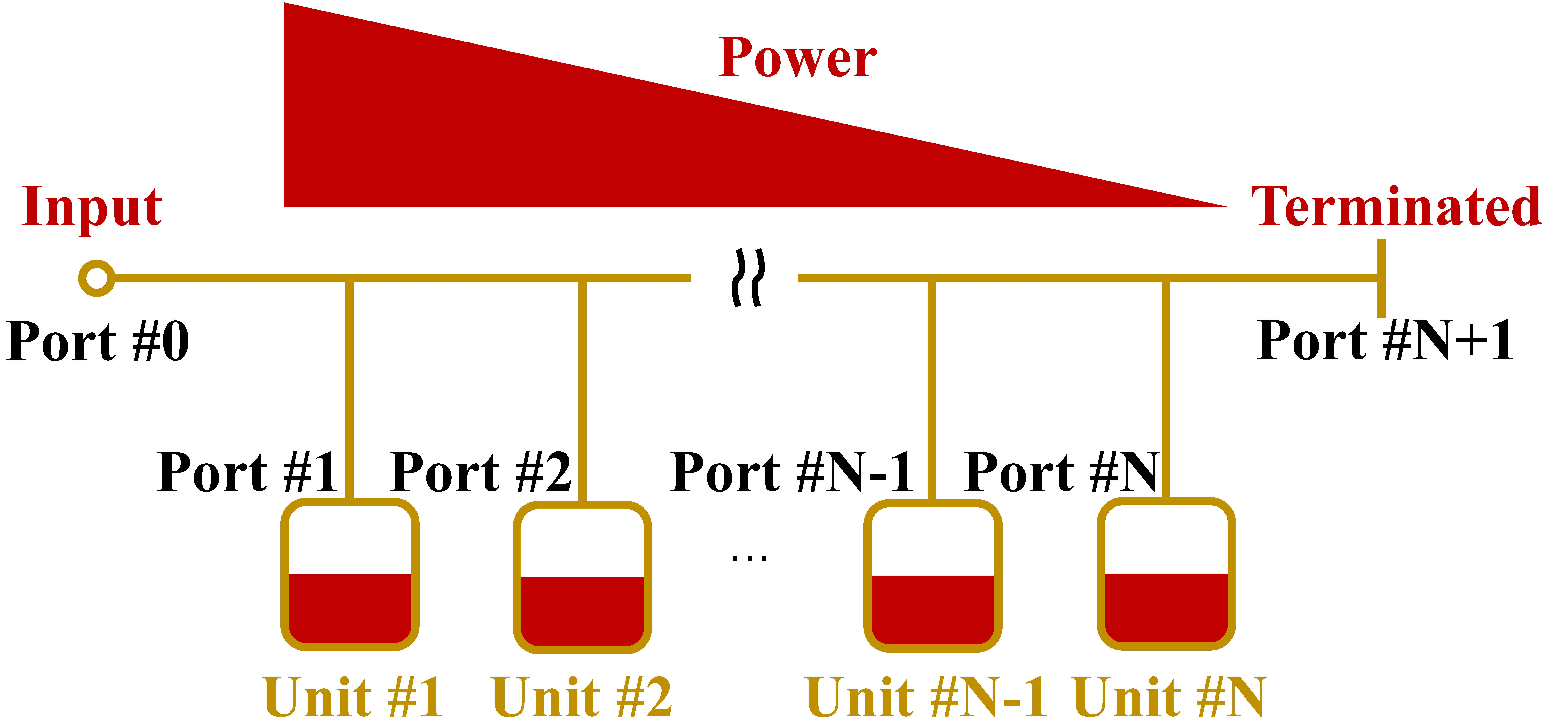}
	\caption{Layout of the parallel-coupled waveguide.}
	\label{fig_waveguide_layout}
\end{figure}

The layout of a single parallel-coupled waveguide applied in the polarizable TDC is illustrated in Fig.~\ref{fig_waveguide_layout}. For $N$ deflecting units with the same polarization, the parallel-coupled waveguide consists of $N$ cascaded identical three-port T-junctions, where the input power is fed through Port \#$0$. The input power is equally distributed to the deflecting units with the desired phase advance by properly designing the T-junctions and correctly terminating Port \#$N\!+\!1$~\cite{Tantawi_PRAB2020,Jiang_PRAB2021}.

\subsection{Analysis of the parallel-coupled waveguide}\label{sec.IV.A}
\begin{figure}[!htb]
	\centering
	\includegraphics*[width=0.5\columnwidth]{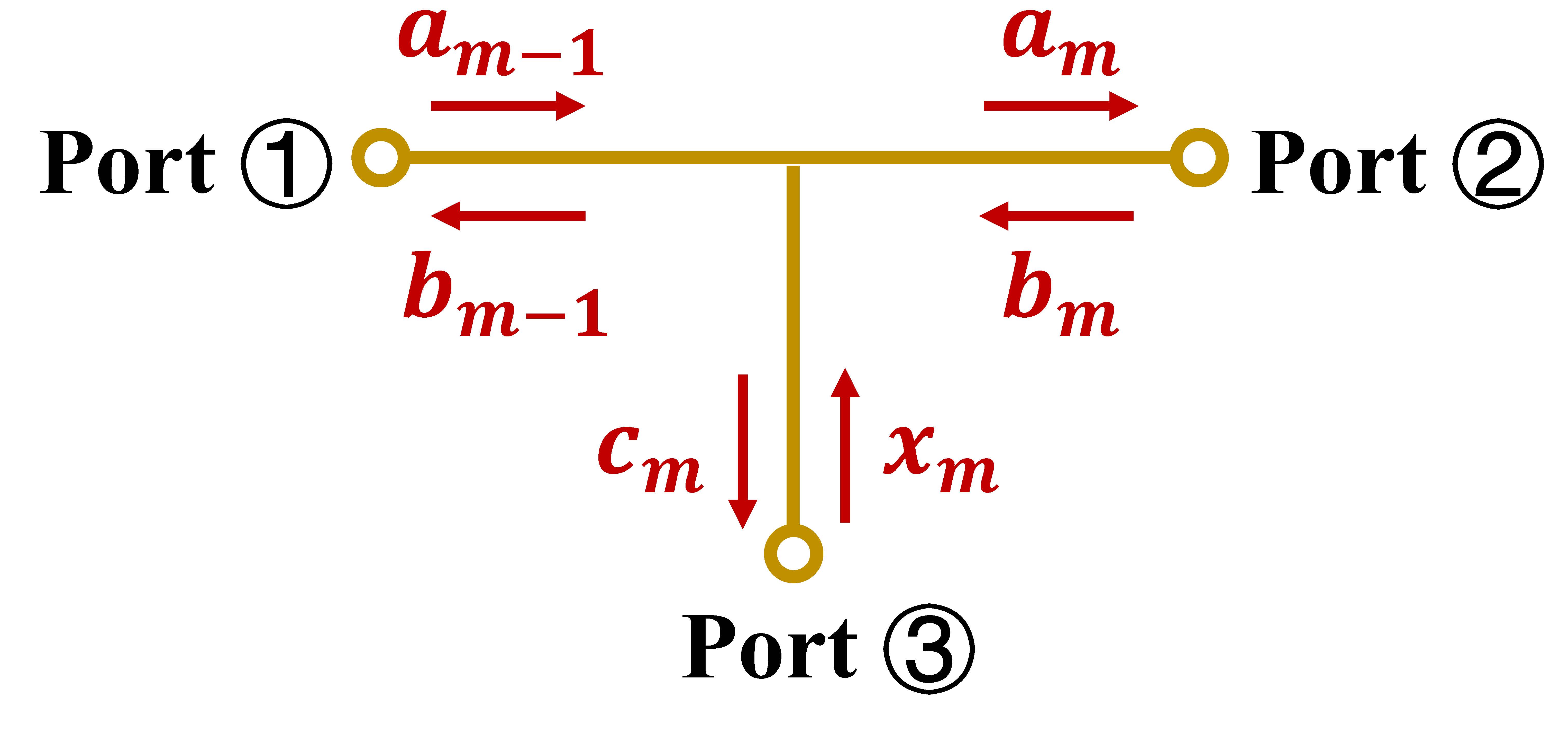}
	\caption{Layout of a single T-junction.}
	\label{fig_Tjunction_layout}
\end{figure}

The layout of a single T-junction is illustrated in Fig.~\ref{fig_Tjunction_layout}, where Port \ding{174} connects to the deflecting unit, and Port \ding{172} and Port \ding{173} connect to the upstream and downstream T-junctions, respectively.

For reciprocal and lossless T-junctions, the scattering vectors of the $m_{th}$ T-junction can be expressed as~\cite{Tantawi_PRAB2020,Jiang_PRAB2021}
\begin{equation}
	\begin{aligned}
		\begin{bmatrix}
			b_{m-1} \\
			a_{m} \\
			c_{m}
		\end{bmatrix}
		=&\frac{1}{2}
		\begin{bmatrix}
			e^{j\theta}-u & e^{j\theta}+u & v \\
			e^{j\theta}+u & e^{j\theta}-u & -v \\
			v & -v & \frac{2u^*v}{v^*}
		\end{bmatrix}
		\begin{bmatrix}
			a_{m-1} \\
			b_{m} \\
			x_{m}
		\end{bmatrix}
		\\
		\equiv &S_{Tj}
		\begin{bmatrix}
			a_{m-1} \\
			b_{m} \\
			x_{m}
		\end{bmatrix}
	\end{aligned},
\end{equation}
where $u$ and $v$ are complex numbers satisfying $|u|^2+|v|^2/2=1$, $u^*$ and $v^*$ are their complex conjugates, and $\theta$ is a real number.

For a critically coupled deflecting unit with $x_m$=0, the vectors at Port \ding{172} and Port \ding{173} follow
\begin{equation}
	\label{eq_am_bm}
	\begin{bmatrix}
		a_{m} \\
		b_{m}
	\end{bmatrix}
	=\frac{1}{e^{j\theta}+u}
	\begin{bmatrix}
		2ue^{j\theta} & e^{j\theta}-u\\
		u-e^{j\theta} & 2
	\end{bmatrix}
	\begin{bmatrix}
		a_{m-1} \\
		b_{m-1} \\
	\end{bmatrix},
\end{equation}
and the incident vector to the unit from Port \ding{174} is
\begin{equation}
	\begin{aligned}
		c_{m}=&\frac{v(a_m-e^{j\theta}b_m)}{e^{j\theta}+u}\\
		=&\frac{v(e^{j\theta}a_{m-1}-b_{m-1})}{e^{j\theta}+u}.
	\end{aligned}
\end{equation}

Similarly, the incident vector to the previous unit with the same polarization is
\begin{equation}
	c_{m-1}=\frac{v(a_{m-1}-e^{j\theta}b_{m-1})}{e^{j\theta}+u}.
\end{equation}

In the designed polarizable TDC, the incident power to each deflecting unit with the same polarization is identical with the same RF phase. Therefore, $e^{j\theta}=1$ and Eq.~\eqref{eq_am_bm} can be further rewritten as
\begin{equation}
	\begin{aligned}
		\begin{bmatrix}
			a_{m} \\
			b_{m}
		\end{bmatrix}
		&=\left\lbrace 
		\begin{bmatrix}
			1 & 0 \\
			0 & 1
		\end{bmatrix}
		+\frac{1-u}{1+u}
		\begin{bmatrix}
			-1 & 1 \\
			-1 & 1
		\end{bmatrix}
		\right\rbrace 
		\begin{bmatrix}
			a_{m-1} \\
			b_{m-1}
		\end{bmatrix}
		\\
		&=\left\lbrace 
		\begin{bmatrix}
			1 & 0 \\
			0 & 1
		\end{bmatrix}
		+\frac{m(1-u)}{1+u}
		\begin{bmatrix}
			-1 & 1 \\
			-1 & 1
		\end{bmatrix}
		\right\rbrace 
		\begin{bmatrix}
			a_{0} \\
			b_{0}
		\end{bmatrix}
	\end{aligned}.
\end{equation}

When Port \#$N\!+\!1$ in Fig.~\ref{fig_waveguide_layout} is shorted, $a_N+b_N=0$, and the global reflection coefficient of the parallel-coupled waveguide is 
\begin{equation}
	s_{00}=\frac{b_0}{a_0}=\frac{2N(1-u)-(1+u)}{2N(1-u)+(1+u)}.
\end{equation}

When $N$=2, the optimal value of $u$ that minimizes $s_{00}$ is 0.6, and the corresponding $|v|$ is 1.131. The optimal scattering matrix is
\begin{equation}
	S_{Tj,opt}=
	\begin{bmatrix}
		0.200& 0.800& 0.566e^{j\phi} \\
		0.800& 0.200& -0.566e^{j\phi} \\
		0.566e^{j\phi}& -0.566e^{j\phi}& 0.600e^{2j\phi}
	\end{bmatrix},
\end{equation}
where $e^{j\phi}$ is a phase factor determined by the waveguide length of Port \ding{174} in Fig.~\ref{fig_Tjunction_layout}. The value of $e^{j\phi}$ does not affect the physical design in the polarizable TDC since the deflecting units are critically coupled to the waveguide.

It should be noted that the above derivation is valid only at the resonant frequency of the deflecting unit ($x_{m}=0$). If the operating frequency deviates from resonance, such as in the case of multi-unit models with large $S_{31}$ discussed in Sec.~\ref{sec.III.C}, both the amplitude and phase of $c_{m}$ may be affected since $S_{Tj,opt}$ is frequency-dependent. The resulting deviation in $c_{m}$ depends on the bandwidth of the T-junction. Therefore, it is important to achieve high isolation between deflecting units and to avoid frequency shift between the deflecting unit and the deflecting chain.

\subsection{Design of the T-junction}\label{sec.IV.B}
\begin{figure}[!htb]
	\centering
	\includegraphics*[width=0.5\columnwidth]{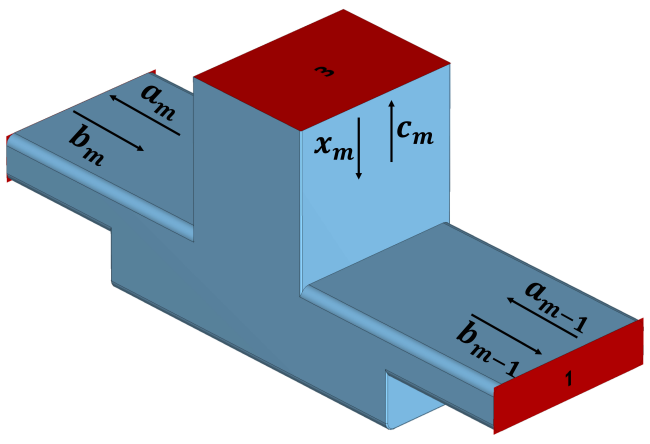}
	\caption{CST simulation model of a single T-junction.}
	\label{fig_Tjunction_single}
\end{figure}

The single T-junction is designed using the frequency domain solver, as illustrated in Fig.~\ref{fig_Tjunction_single}. Realistic edge rounding is included in the model based on machining considerations.

To limit the weight of the entire structure, the waveguide dimensions of Port \ding{172} and Port \ding{173} are reduced from the standard WR-284 (72.14~mm $\times$ 34.04~mm) to 58.07~mm $\times$ 15.00~mm. By optimizing the dimensions of the bump opposite to Port \ding{174}, the scattering matrix of the T-junction is designed as
\begin{equation}
	S_{Tj,CST}=
	\begin{bmatrix}
		0.199& 0.801& 0.565e^{j\phi} \\
		0.801& 0.199& -0.565e^{j\phi} \\
		0.565e^{j\phi}& -0.565e^{j\phi}& 0.601e^{2j\phi}
	\end{bmatrix},
\end{equation}
which closely matches $S_{Tj,opt}$.

\begin{figure}[!htb]
	\centering
	\includegraphics*[width=1\columnwidth]{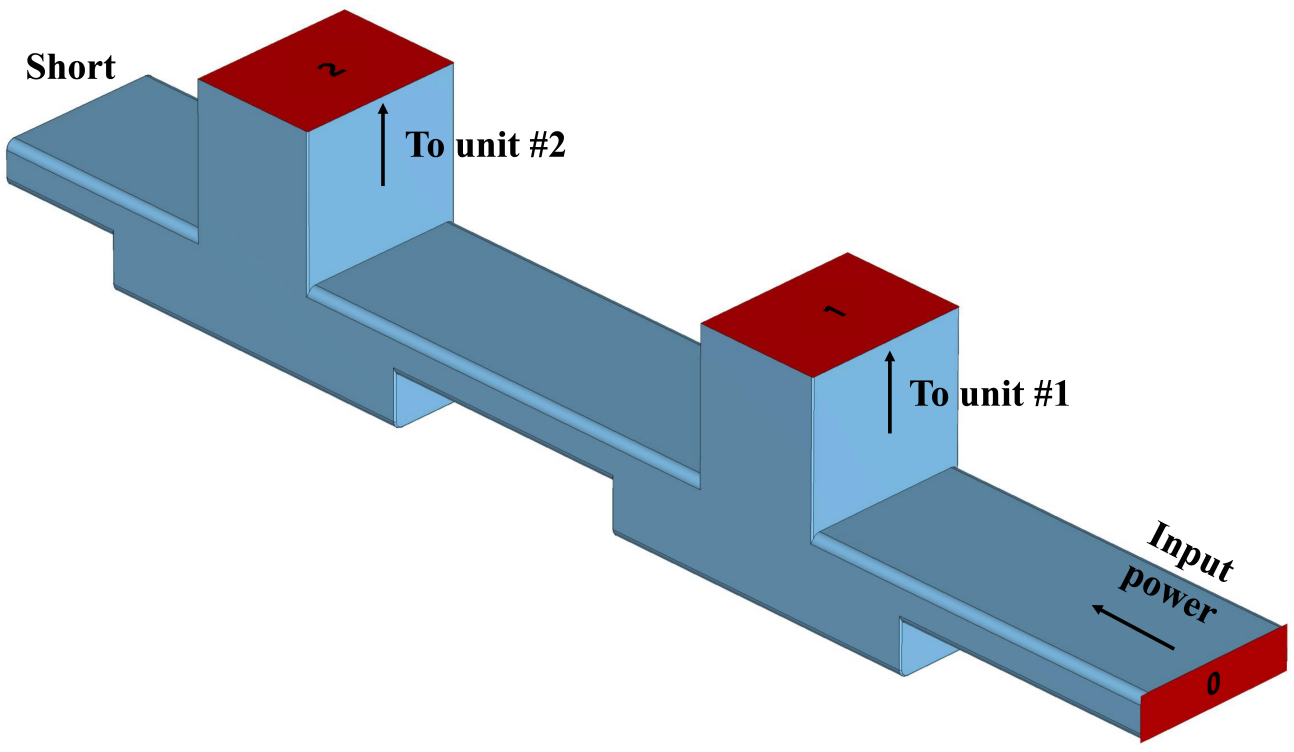}
	\caption{CST simulation model of the cascaded T-junctions.}
	\label{fig_Tjunction_cascade}
\end{figure}

\begin{figure}[!htb]
	\centering
	\includegraphics*[width=1\columnwidth]{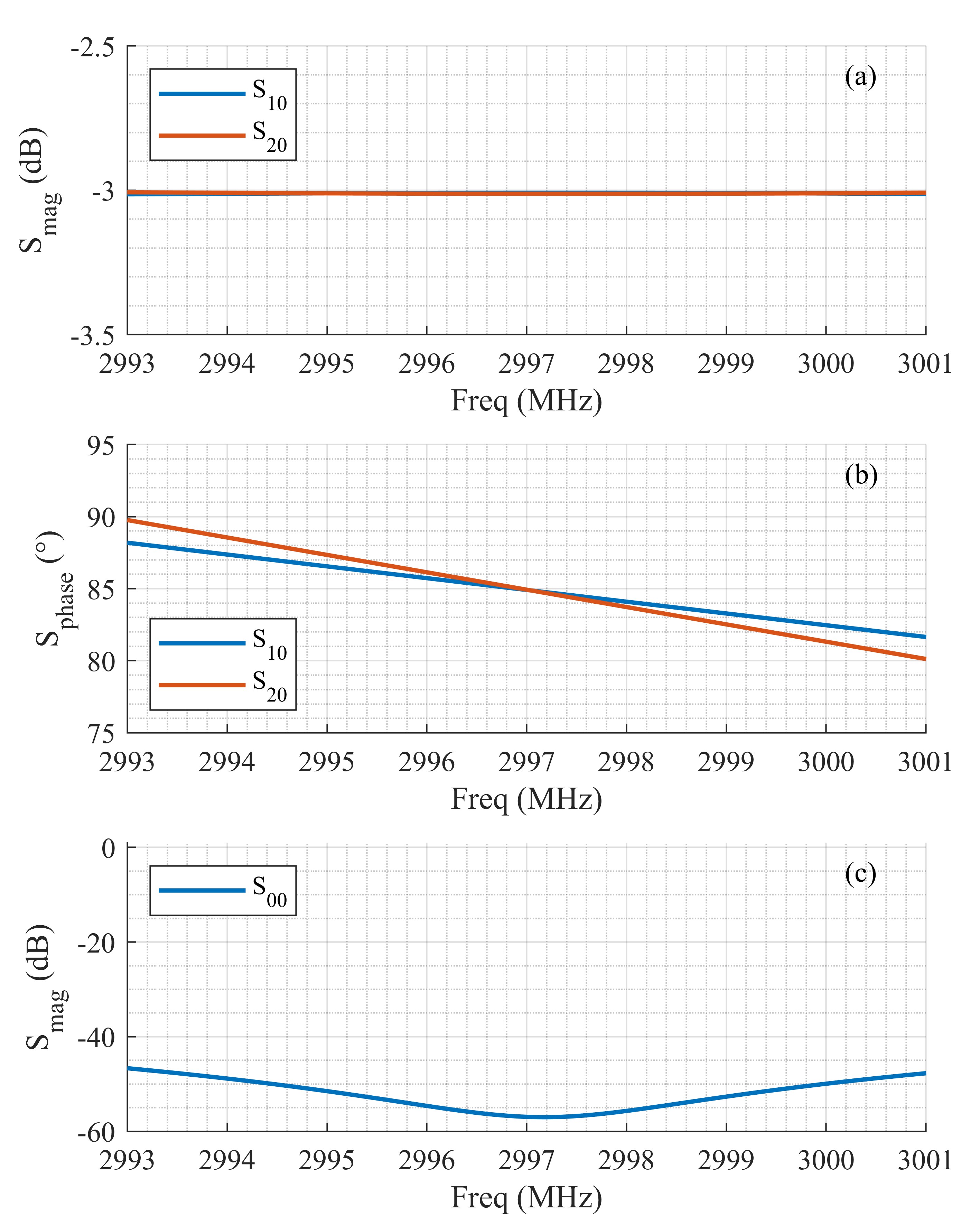}
	\caption{Simulation results of the cascaded T-junctions. (a, b) Magnitude and phase of the transmission coefficient from the power source to the deflecting units. (c) Magnitude of the global reflection coefficient.}
	\label{fig_Tjunction_results}
\end{figure}

Two T-junctions are then connected, with Port \ding{173} of the downstream junction shorted, as illustrated in Fig.~\ref{fig_Tjunction_cascade}. The simulated S-parameters are illustrated in Fig.~\ref{fig_Tjunction_results}. At the operating frequency of 2997.22~MHz, the input power is equally divided between the two ports feeding the deflecting units with identical phase, while the global reflection coefficient $s_{00}$ is below -50~dB. The results agree well with the theoretical analysis in Sec.~\ref{sec.IV.A} and validate the parallel-coupled waveguide design. It should be noted that while the magnitude of the transmission coefficient remains nearly flat in the considered frequency range, the phase exhibits a more pronounced frequency dependence. Therefore, the isolation between units is necessary as discussed in Sec.~\ref{sec.III.C}.

\section{Physical design of the TDC assembly}\label{sec.V}
\begin{figure}[!htb]
	\centering
	\includegraphics*[width=1\columnwidth]{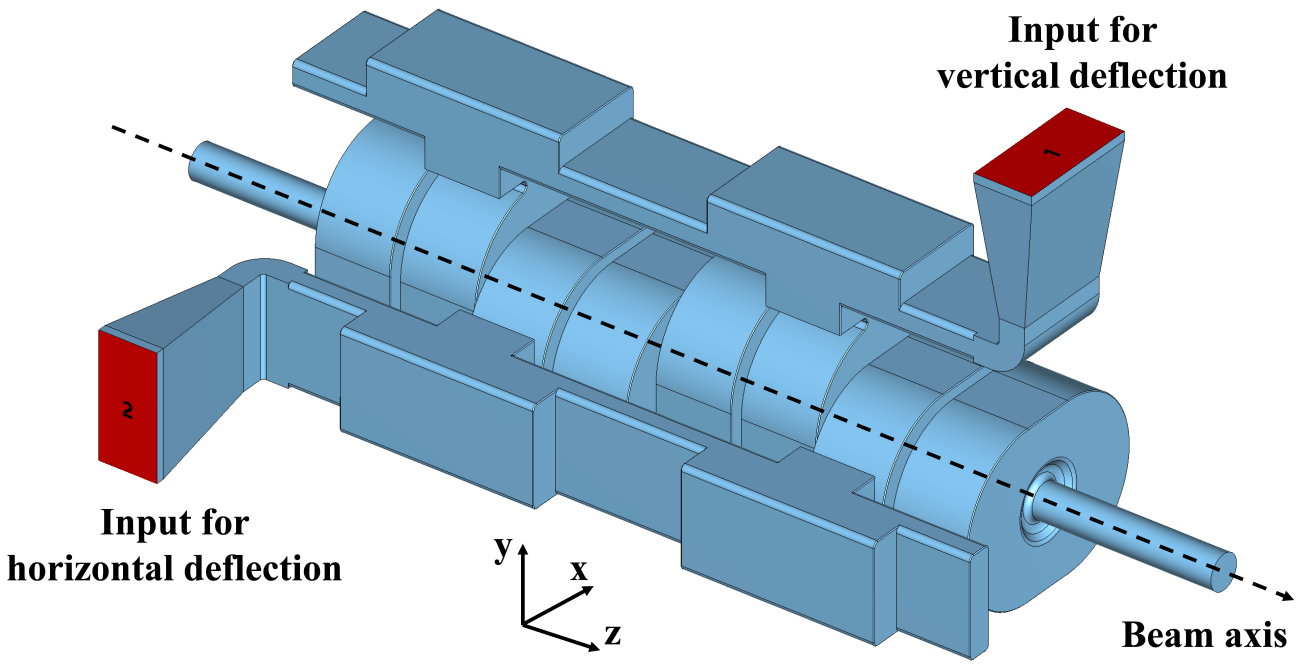}
	\caption{The entire TDC assembly with transition sections to the standard WR-284 waveguide.}
	\label{fig_structure_port}
\end{figure}

Finally, the deflecting chains are connected to the parallel-coupled waveguide to form the complete TDC assembly, as illustrated in Fig.~\ref{fig_structure_port}. The waveguide sections between the deflecting cells and the parallel-coupled waveguide are minimized to reduce the overall assembly weight.

\subsection{Steady-state study}\label{sec.V.A}
\begin{figure}[!htb]
	\centering
	\includegraphics*[width=1\columnwidth]{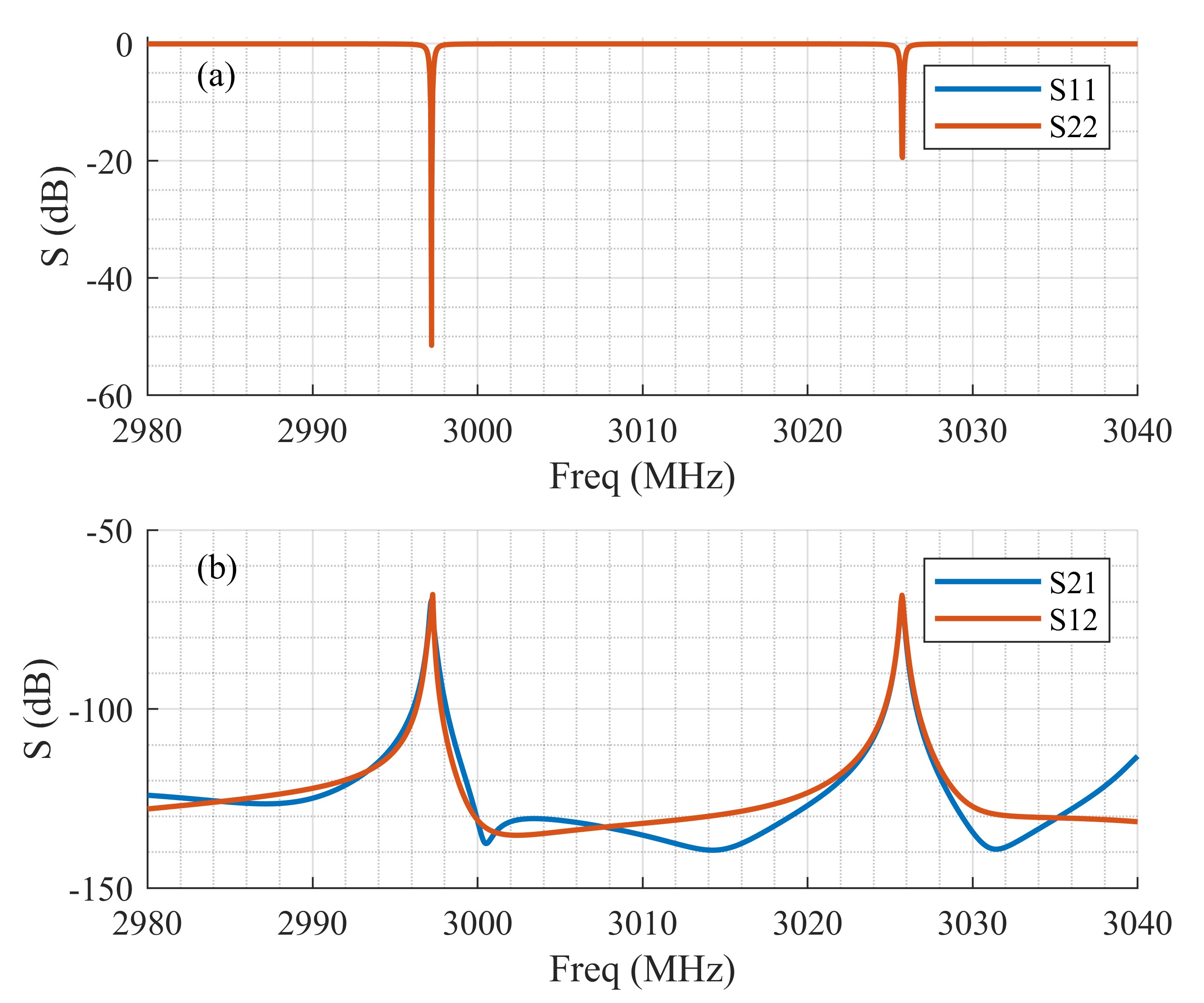}
	\caption{S-parameters of the TDC structure. (a) Reflection coefficient. (b) Transmission coefficient between the two input ports.}
	\label{fig_structure_S}
\end{figure}

The S-parameters of the TDC structure are illustrated in Fig.~\ref{fig_structure_S}, which confirm that each deflecting chain resonates at 2997.22~MHz, with the deflecting units critically coupled to the parallel-coupled waveguide. Meanwhile, the two deflecting chains are well isolated from each other with transmission levels below -60~dB.

\begin{figure}[!htb]
	\centering
	\includegraphics*[width=1\columnwidth]{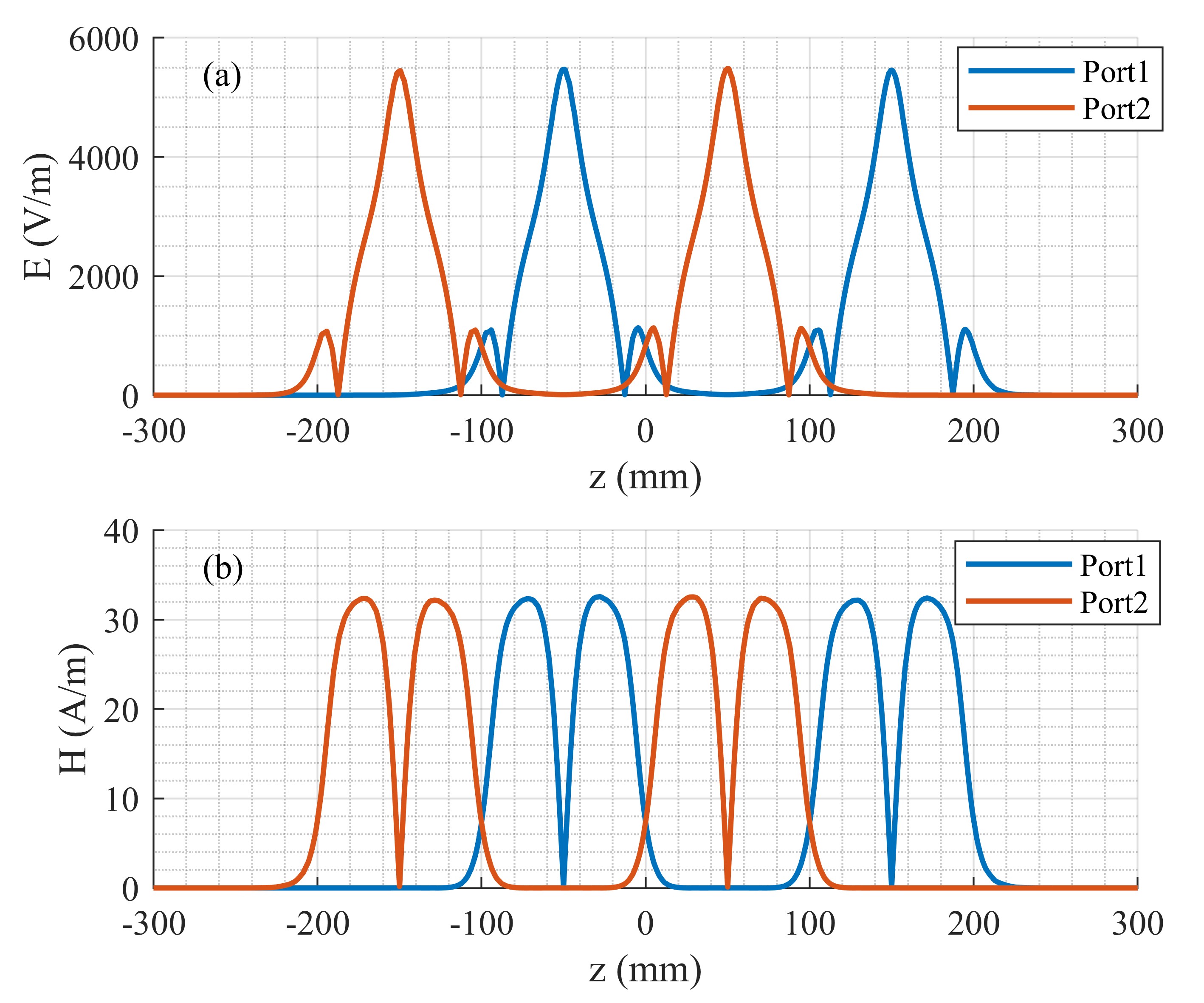}
	\caption{On-axis electric field (a) and magnetic field (b) of the deflecting chains. When fed by Port 1 (2), the on-axis field contains $E_y$ ($E_x$) and $H_x$ ($H_y$) components. The input power of each port is 0.5~W.}
	\label{fig_structure_EH}
\end{figure}

The on-axis field distribution when the power is individually fed from the two waveguide ports is illustrated in Fig.~\ref{fig_structure_EH}. The fields in the two units with the same polarization maintain good balance, indicating that the units resonate at the same frequency and the input power is equally distributed among them.

For the TDC assembly, $r_{\perp, TDC}$ is defined when RF power fed only into Port~1 as
\begin{widetext}
	\begin{equation}
		\label{eq_r_perp_TDC}
		r_{\perp, TDC}=\frac{\{ \max \limits_{\phi} \{ \int _{0}^{L_{TDC}} [E_y(z)\cos (2\pi f_{def}z/c+\phi)+c\mu H_x(z)\sin (2\pi f_{def}z/c+\phi)]dz\} \}^2}{N_{cell}L_{cell}P_{TDC}/2},
	\end{equation}
\end{widetext}
where $L_{TDC}$ is the length of the TDC assembly and $P_{TDC}$ is the total power dissipated in the assembly, including the parallel-coupled waveguides.
	
The corresponding deflecting voltage is defined as
\begin{equation}
	\label{eq_V_def_TDC}
	V_{def, TDC}=\sqrt{\frac{N_{cell}}{2}r_{\perp, TDC}L_{cell}P_{TDC}},
\end{equation}
where $P_{TDC}\approx P_{in}$ due to the low reflection as illustrated in Fig.~\ref{fig_structure_S}(a).

When RF power is fed into the full TDC assembly, the peak surface fields remain located at the nose cones and irises as discussed in Sec.~\ref{sec.III.D}, while the fields in the parallel-coupled waveguides are substantially lower.

The design parameters of the TDC assembly are summarized in Table~\ref{tab_cell_parameters}. The values are slightly lower than those of the deflecting unit and the deflecting chain due to the additional power dissipation of the parallel-coupled waveguides.

\subsection{Transient analysis}\label{sec.V.B}
\begin{figure}[!htb]
	\centering
	\includegraphics*[width=1\columnwidth]{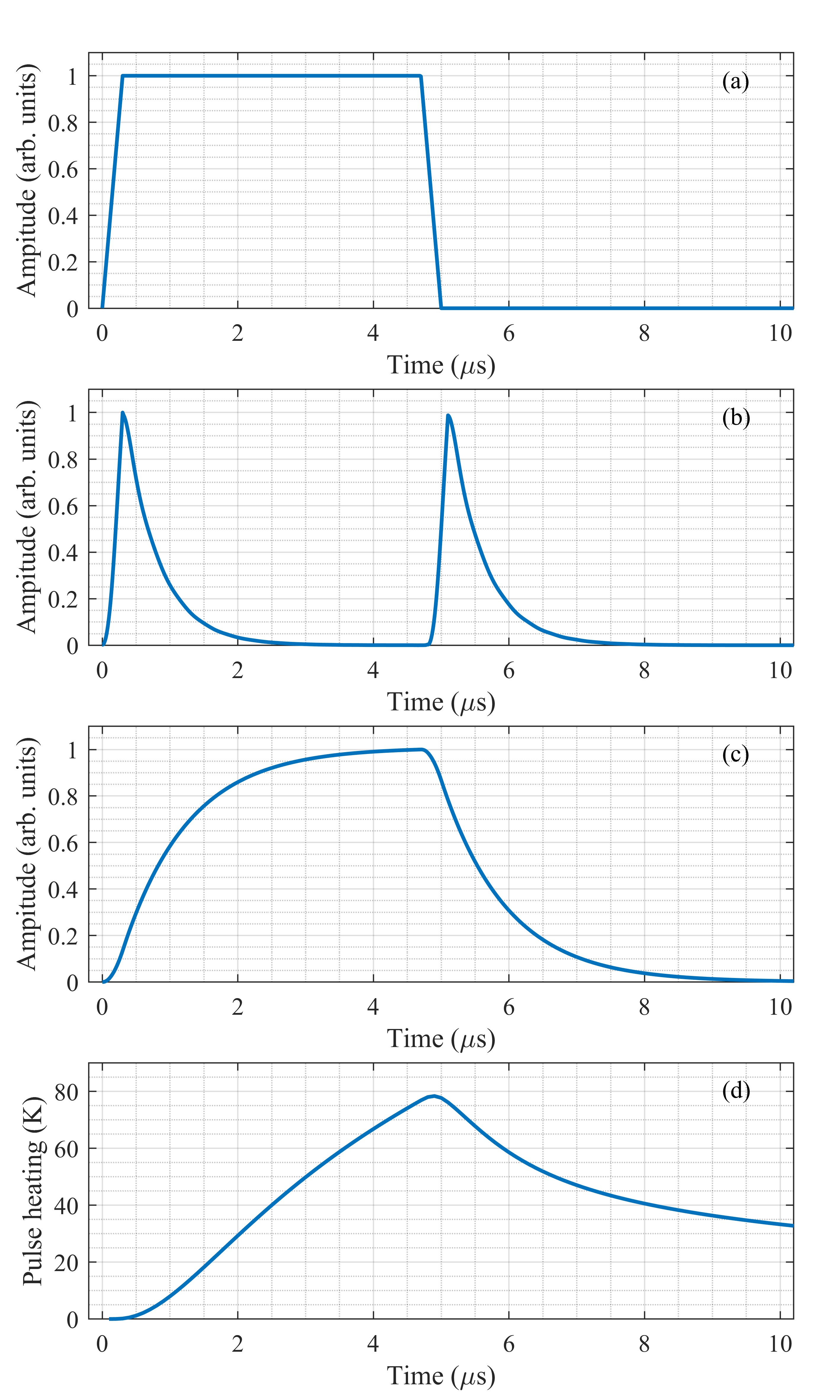}
	\caption{(a) The input RF pulse from klystron. (b) The reflection signal from the TDC. (c) The probe signal. (d) Pulse heating.}
	\label{fig_structure_transient}
\end{figure}

Transient analysis is important for structures adopting the parallel-coupled scheme~\cite{Jiang_PRAB2021}, especially for the proposed polarizable TDC with a high quality factor. Based on the klystron output, the input RF pulse is set to have a total duration of 5~$\mu$s, including a 0.3~$\mu$s rising edge, a 4.4~$\mu$s flat top, and a 0.3~$\mu$s falling edge, as illustrated in Fig.~\ref{fig_structure_transient}(a).

The reflection signal is obtained by performing an inverse Fourier transform of the product of the input pulse spectrum and the $S_{11}$ response of the structure (Fig.~\ref{fig_structure_S}, phase not shown). The pulse shape is consistent with the expected behavior of standing-wave cavities, as illustrated in Fig.~\ref{fig_structure_transient}(b). 

\begin{figure}[!htb]
	\centering
	\includegraphics*[width=1\columnwidth]{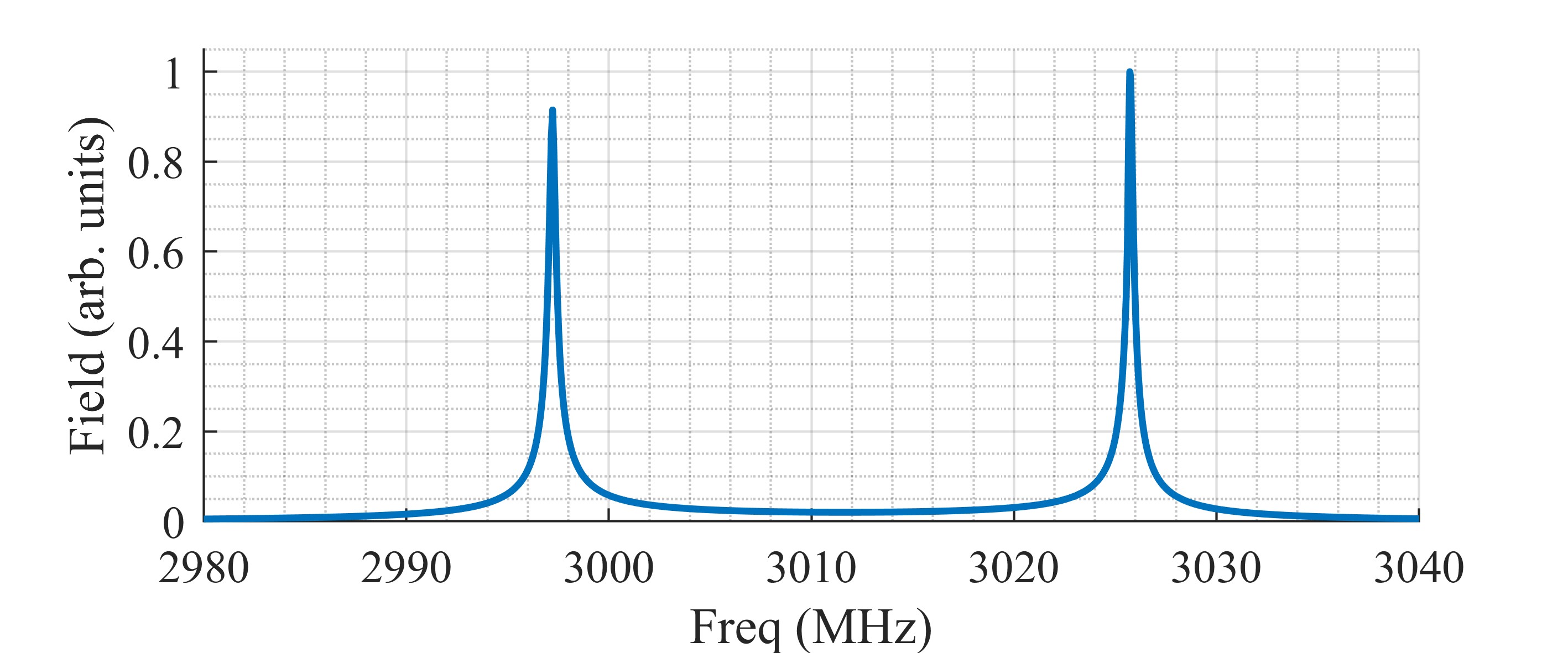}
	\caption{Frequency domain magnitude of the probe response in the polarizable TDC.}
	\label{fig_structure_probe}
\end{figure}

A magnetic probe is placed on axis to study the transient field evolution inside the TDC structure, and its frequency-domain response is illustrated in Fig.~\ref{fig_structure_probe}. Using the same procedure as for the reflection calculation, the temporal build-up and decay of the probe signal are obtained as illustrated in Fig.~\ref{fig_structure_transient}(c). The probe signal increases smoothly without noticeable beating, indicating effective suppression of the $0$-mode excitation.

Since the deflecting units are critically coupled to the waveguide, the filling time of the standing-wave units $\tau$ is
\begin{equation}
	\tau=\frac{Q_{0,TDC}}{2\pi f_{def}},
\end{equation}
where the field inside the units follows $E(t)=E_{0}[1-exp(-t/\tau)]$, and $E_{0}$ is the steady-state value. 

$\tau$ is therefore calculated to be 0.98~$\mu$s based on the RF parameters listed in Table~\ref{tab_cell_parameters}. With a 4.4~$\mu$s flat-top duration of the input pulse, the maximum field inside the structure reaches 98.9\% of the steady-state value, which is sufficient for diagnostic applications for the 100~MeV beam at the injector exit.

Pulse heating of the location with $H_{surf,max}$ can be derived as
\begin{equation}
	\bigtriangleup T(t)=\frac{1}{2}\sqrt{\frac{\mu f_{def} \rho _{res}}{\rho c_{\epsilon}k}}\int _{0}^{t}\frac{|H_{surf,max}(t')|^2}{\sqrt{t-t'}}dt',
\end{equation}
where $\rho _{res}$, $\rho$, $c_{\epsilon}$, and $k$ denote the electrical resistivity, the density, the specific heat at constant strain, and the thermal conductivity of copper, respectively~\cite{Pritzkau_PRAB2002}. Based on the transient magnetic field in Fig.~\ref{fig_structure_transient}(c), the calculated pulse heating is illustrated in Fig.~\ref{fig_structure_transient}(d). The peak pulse heating is 78.39~K.

\section{Beam dynamics analysis}\label{sec.VI}
The beam dynamics of the complete TDC assembly is studied using the tracking code ASTRA~\cite{ASTRA}, which adopts three-dimensional electromagnetic fields simulated by the frequency-domain solver of CST.

When a charged bunch traverses a TDC structure, the transverse voltage imprinted on the beam depends on the RF phase $\phi$ as $V=V_{def}\sin(\phi)$~\cite{Shi_Thesis}. For beam diagnostic applications, the zero-crossing phase is typically used where the transverse voltage varies approximately linearly with the RF phase, therefore allowing the bunch to be linearly stretched along the polarization direction.

It should be noted that a beam position offset in the polarization direction is also introduced at the zero-crossing phase since the deflecting cells operate in the standing-wave mode~\cite{Shi_Thesis}. The offset for a 100~MeV electron bunch is 0.81~mm at the TDC exit when the input power is 7~MW. This offset can be compensated by a slight RF phase shift which does not affect the linearity of the beam stretching.

\begin{figure}[!htb]
	\centering
	\includegraphics*[width=1\columnwidth]{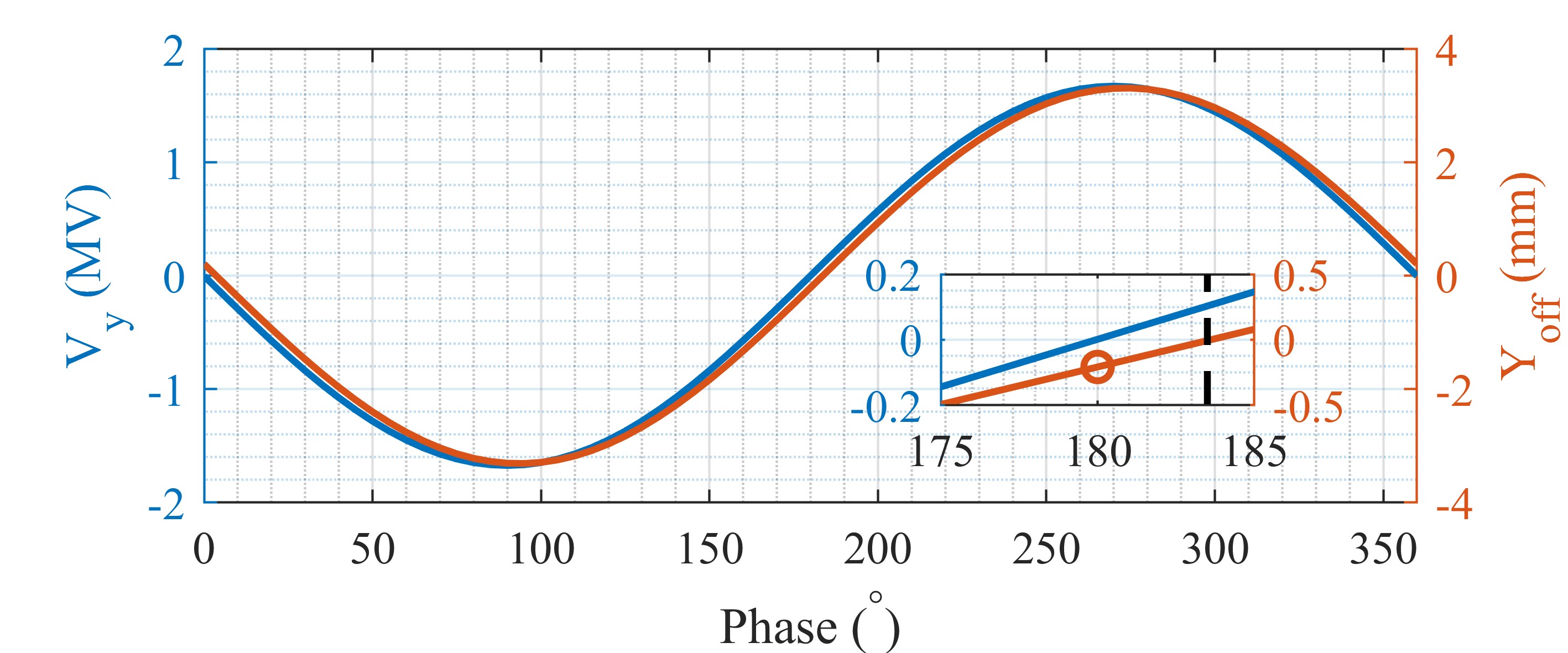}
	\caption{Transverse voltage and beam off-axis at the TDC exit as a function of the TDC RF phase. Inset: zoom-in view near the zero-crossing phase. The circle indicates the beam offset at the zero-crossing phase and the black dashed line presents the phase to compensate the beam offset at the TDC exit.}
	\label{fig_dynamics_phase}
\end{figure}

Figure~\ref{fig_dynamics_phase} illustrates the single-particle tracking results when only the vertical deflecting chain is driven by RF power. The beam energy is 100~MeV and the input power is scaled to 0.5~MW to avoid particle loss at the aperture under high deflecting voltages. The maximum deflecting voltage is 1.67~MV, which is consistent with the value calculated from the RF parameters in Table~\ref{tab_cell_parameters}.

\begin{figure}[!htb]
	\centering
	\includegraphics*[width=1\columnwidth]{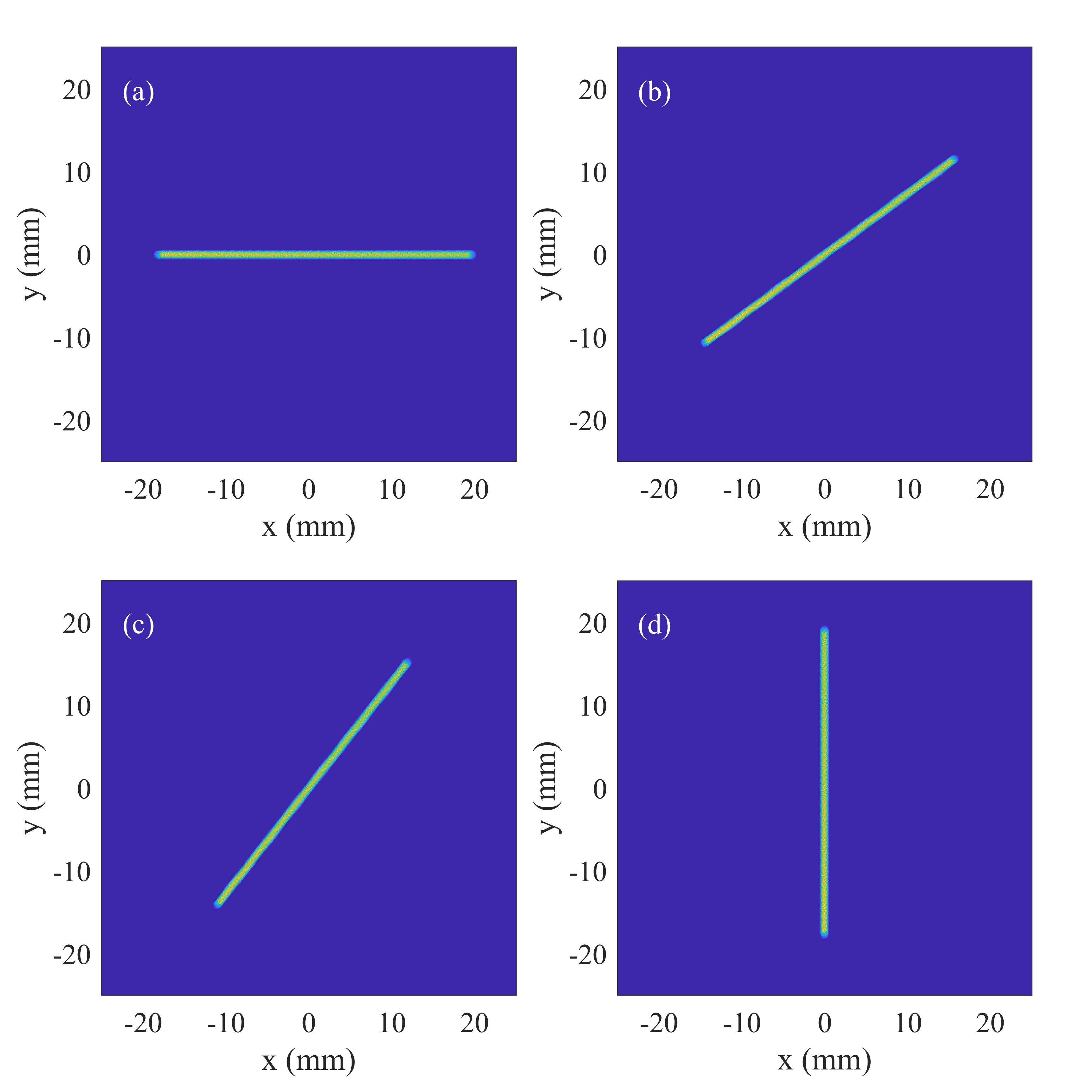}
	\caption{Transverse beam distribution at 1~m downstream of the TDC exit. The electron beam at the TDC entrance has a uniform longitudinal distribution with a 3~mm length and a two-dimensional uniform transverse distribution with a 0.5~mm radius. (a-d) Horizontal, 30$^{\circ}$, 60$^{\circ}$, and vertical polarization with 7.00/0.00~MW, 5.25/1.75~MW, 1.75/5.25~MW, and 0.00/7.00~MW input power to the horizontal/vertical deflecting chain.}
	\label{fig_dynamics_rotate}
\end{figure}

When the relative phase between the two deflecting chains is properly adjusted by the phase shifter, a charged bunch can traverse at the zero-crossing phase of both chains and variable polarization can be achieved by controlling the input power to each chain. Figure~\ref{fig_dynamics_rotate} illustrates the tracking results of a 100~MeV electron bunch through the TDC with a total input power of 7~MW and different power distributions between the two deflecting chains, demonstrating the polarization control capability of the proposed TDC structure.

\section{Mechanical design}\label{sec.VII}
\begin{figure}[!htb]
	\centering
	\includegraphics*[width=1\columnwidth]{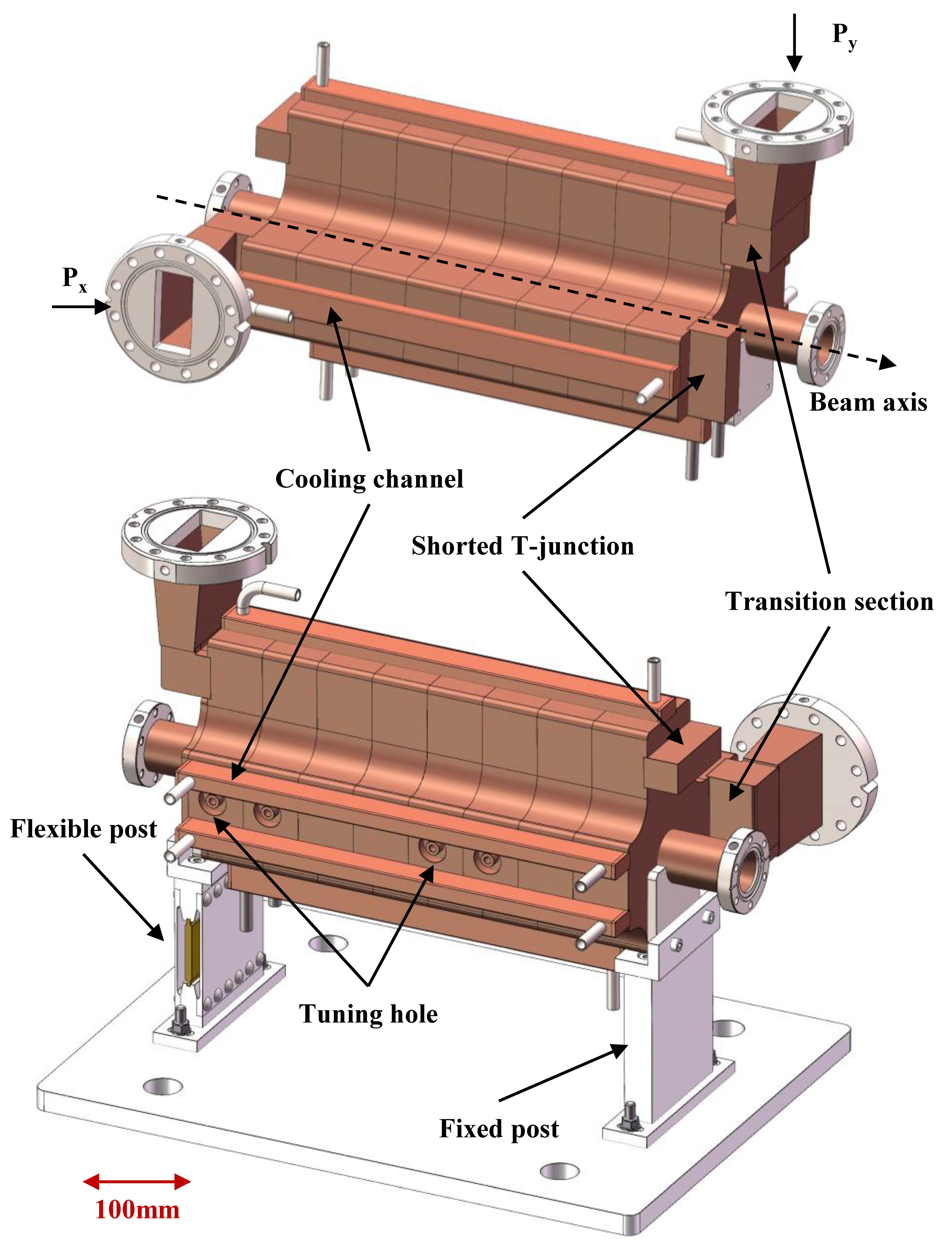}
	\caption{Front-view (top) and back-view (bottom) of the polarizable TDC.}
	\label{fig_mechanic_layout}
\end{figure}

The mechanical design of the polarizable TDC is illustrated in Fig.~\ref{fig_mechanic_layout}. The major components of the structure include the disks containing the deflecting cells and the parallel-coupled waveguides, transition sections to standard WR-284 waveguides, additional straight waveguides for the shorted ports of the T-junctions, cooling channels for stabilizing the operating frequency, and beam pipes with CF-35 flanges. The components are made of oxygen-free copper, except for the stainless steel flanges. The structure is supported at both ends by a fixed post and a flexible post, which is capable of compensating for longitudinal thermal expansion during in-situ baking.

\begin{figure}[!htb]
	\centering
	\includegraphics*[width=1\columnwidth]{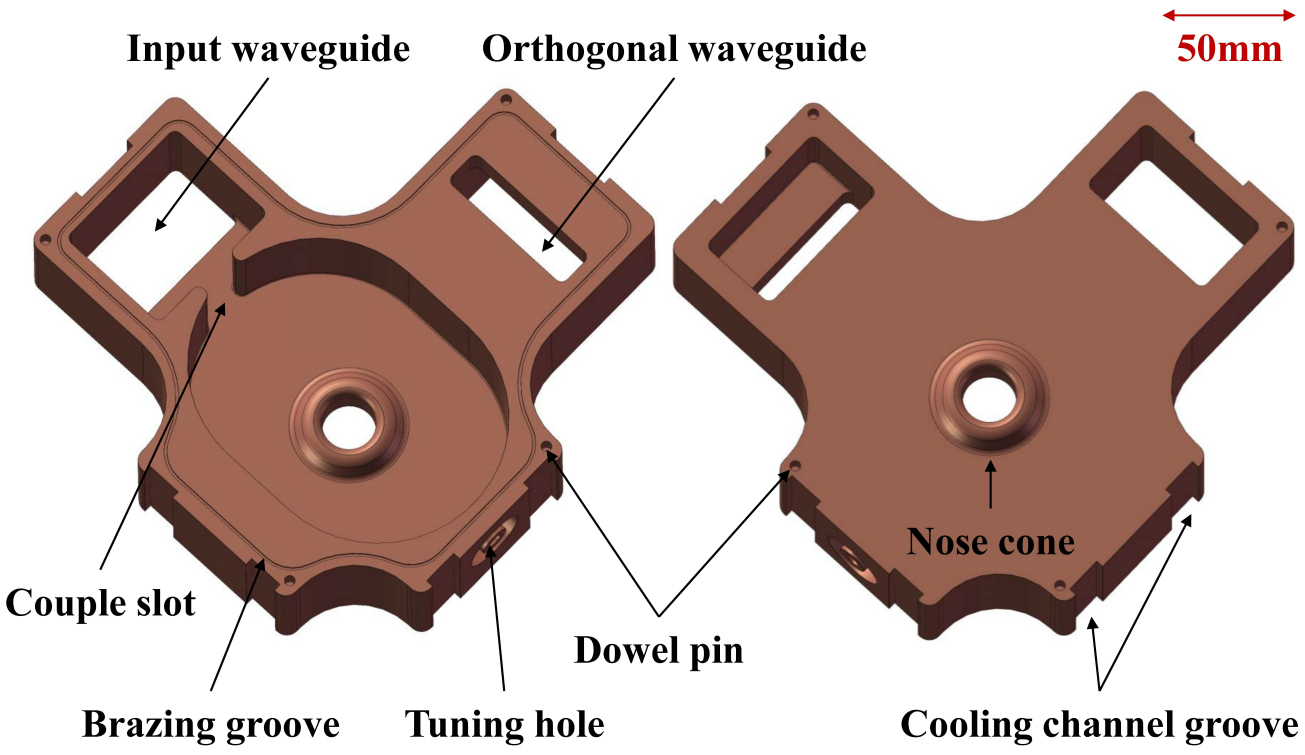}
	\caption{Front-view (left) and back-view (right) of a disk in the polarizable TDC.}
	\label{fig_mechanic_disk}
\end{figure}

The detailed design of the disk is illustrated in Fig.~\ref{fig_mechanic_disk}. A single deflecting cell together with sections of the two parallel-coupled waveguides is machined as one piece. The disk profile is optimized to reduce weight and material usage. The outer profile is fabricated by wire cutting, while the internal features are machined using high-precision CNC processes.

According to the polarization configuration, only one tuning hole is placed on each disk since the opposite side is occupied by the waveguide. A brazing groove is machined along the outer profile of the disk to accommodate Ag–Cu brazing wire. Due to the complex outer geometry, no locating shoulder is used and the disks are aligned using dowel pins prior to brazing.

The overall dimensions and weight of the two prototype structures (excluding the supporting frame) are summarized in Table~\ref{tab_structure_parameters}.

\begin{table}[!htb]
	\centering
	\caption{Mechanical parameters of the TDC prototypes.}
	\label{tab_structure_parameters}
	\begin{ruledtabular}
		\begin{tabular}{c c c}
			Parameter&Short version&Long version\\
			\hline
			Length (mm)&554&993\\
			Height (mm) &300&319\\
			Width (mm) &300&319\\
			Weight (kg) &60&116\\
		\end{tabular}
	\end{ruledtabular}
\end{table}

\section{The polarizable TDC system}\label{sec.VIII}

This section presents the layout of the polarizable TDC system, as well as the detailed physical design of the power divider and the phase shifter.

\subsection{System layout}\label{sec.VIII.A}
\begin{figure}[!htb]
	\centering
	\includegraphics*[width=1\columnwidth]{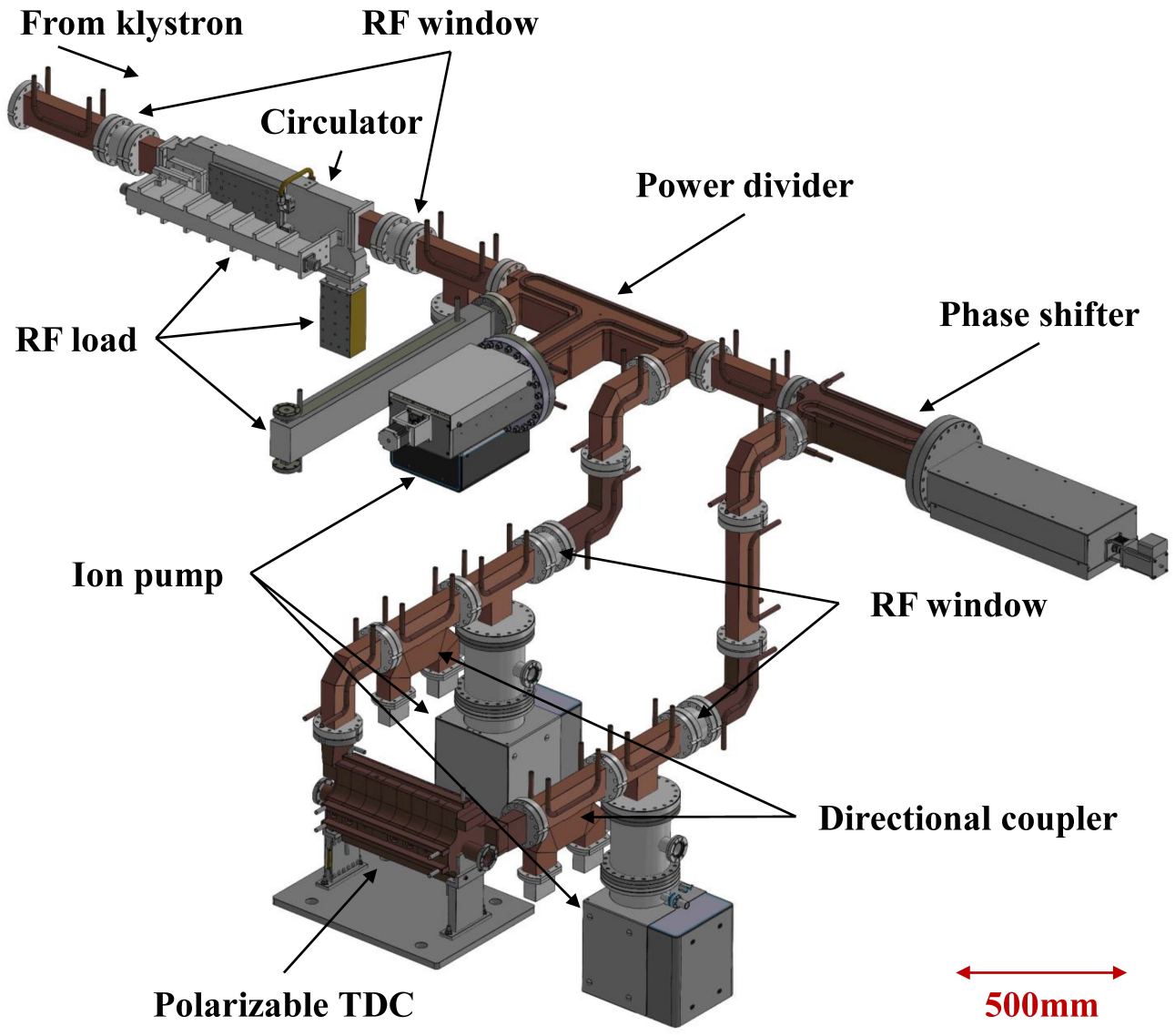}
	\caption{Mechanical layout of the polarizable TDC system.}
	\label{fig_system_layout}
\end{figure}

Figure~\ref{fig_system_layout} illustrates the mechanical layout of the polarizable TDC system, including the TDC and the auxiliary waveguide components. The input power is transmitted to the two RF ports of the TDC through a variable power divider and a phase shifter, allowing the magnitude and phase of the electromagnetic fields in the two deflecting chains to be independently adjusted for arbitrary polarization.

Since the deflecting cells operate in the standing-wave mode, a circulator is employed to protect the klystron from reflected power during the rising and falling edges of the RF pulse. The variable power divider is further designed to provide isolation between the two output ports, preventing reflections from one deflecting chain from affecting the other. The two input ports of the TDC are connected to directional couplers for monitoring the forward and reflected power.

The vacuum system is divided into three zones. The ultra-high vacuum region of the polarizable TDC is maintained by two 50~L/s ion pumps, and two RF windows are placed close to the structure to enable particle-free installation in a temporary clean booth. The high-vacuum region of the power divider and phase shifter is maintained by a single 50~L/s ion pump. The SF$_6$-filled region of the circulator is isolated by RF windows at both ends.

\subsection{Power divider}\label{sec.VIII.B}

\begin{figure}[!htb]
	\centering
	\includegraphics*[width=1\columnwidth]{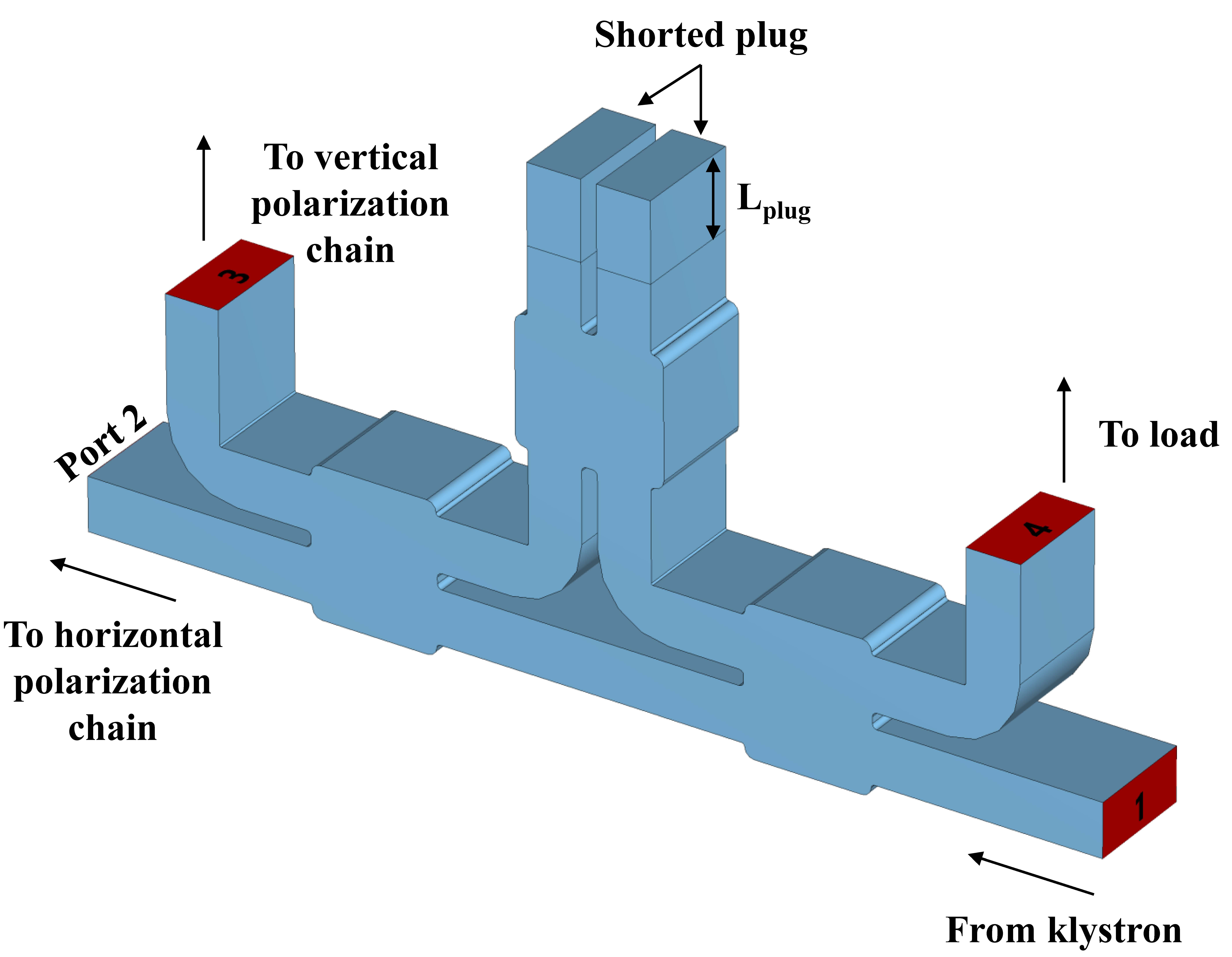}
	\caption{CST simulation model of the variable power divider.}
	\label{fig_powerdivider_model}
\end{figure}

The simulation model of the power divider is illustrated in Fig.~\ref{fig_powerdivider_model}. Ports~1-4 connect to the klystron, the horizontal deflecting chain, the vertical deflecting chain, and a load, respectively. Ports~1 and Port~4 are designed to have high isolation so that the input power from the klystron is divided between the two deflecting chains with a ratio controlled by the movable plug. Since the device is reciprocal, Ports~2 and Port~3 are also isolated, and reflections from the deflecting chains are directed only to Ports~1 and 4 without coupling between the two chains.

\begin{figure}[!htb]
	\centering
	\includegraphics*[width=1\columnwidth]{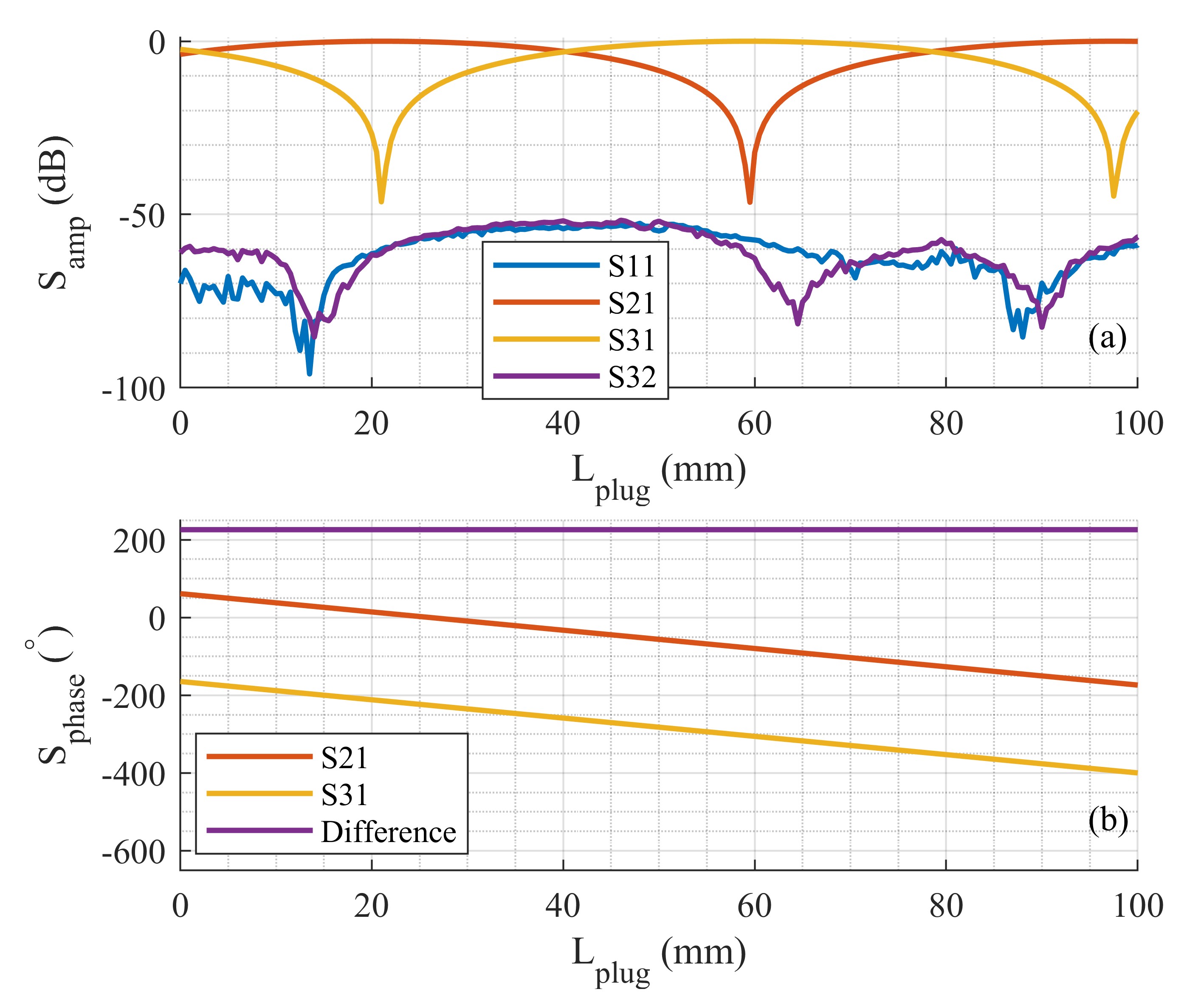}
	\caption{Magnitude (a) and phase (b) of the S-parameters of the power divider as functions of the plug position.}
	\label{fig_powerdivider_S}
\end{figure}

The S-parameters of the power divider at various plug positions are illustrated in Fig.~\ref{fig_powerdivider_S}. A plug travel range of 100~mm provides one complete adjustment cycle from zero to full input power for each deflecting chain. Over the entire range, the reflection at the klystron input port and the transmission between Ports~2/3 and Ports~1/4 remain below -50~dB.

\subsection{Phase shifter}\label{sec.VIII.C}
\begin{figure}[!htb]
	\centering
	\includegraphics*[width=0.85\columnwidth]{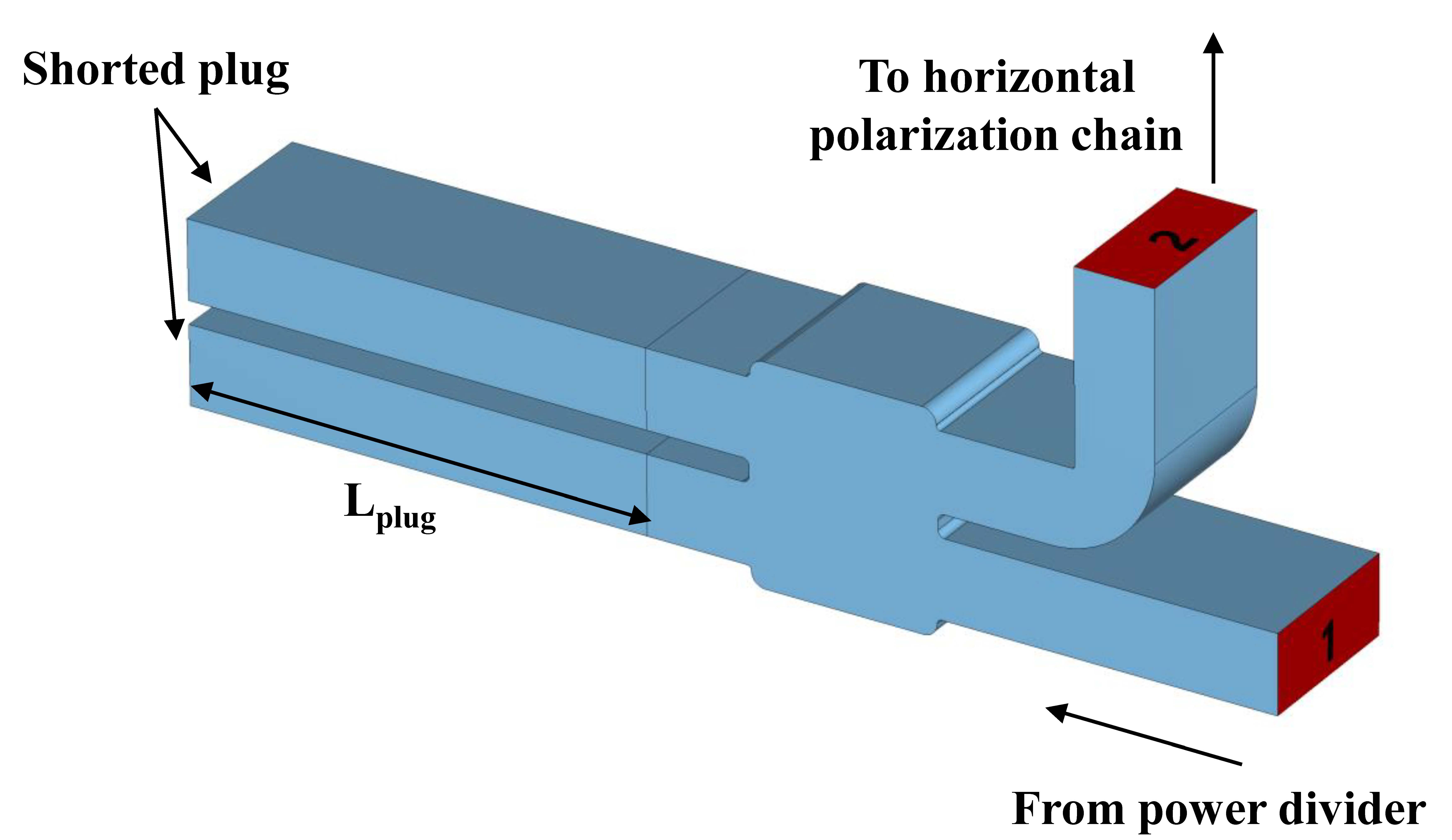}
	\caption{CST simulation model of the phase shifter.}
	\label{fig_phaseshifter_model}
\end{figure}

The simulation model of the phase shifter is illustrated in Fig.~\ref{fig_phaseshifter_model}. The input power from Port~1 is transmitted to Port~2 with the relative phase difference controlled by the movable plug.

\begin{figure}[!htb]
	\centering
	\includegraphics*[width=1\columnwidth]{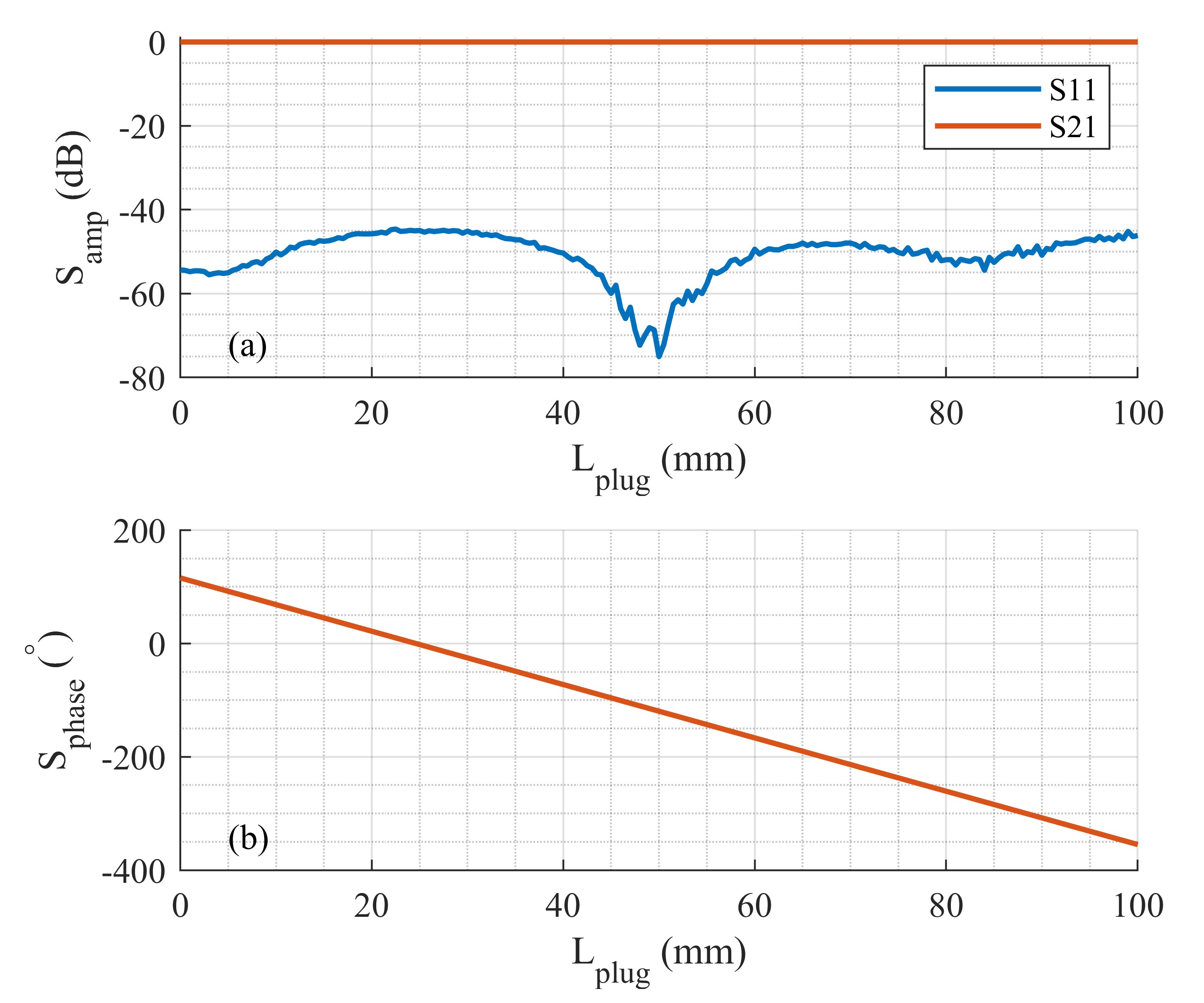}
	\caption{Magnitude (a) and phase (b) of the S-parameters of the phase shifter as functions of the plug position.}
	\label{fig_phaseshifter_S}
\end{figure}

The S-parameters of the phase shifter at various plug positions are illustrated in Fig.~\ref{fig_phaseshifter_S}. The phase shifter is designed to provide minimal reflection and maximum transmission, while the plug travel range of 100~mm enables a phase adjustment range exceeding 450$^{\circ}$.

\section{Conclusion}\label{sec.IX}
In this study, an S-band polarizable transverse deflecting cavity is proposed for multi-dimensional phase space diagnostics at the injector exit of S$^{3}$FEL. The TDC consists of two alternating deflecting chains that provide horizontal and vertical deflection, respectively. The two chains operate at the same frequency and are fed by the parallel-coupled scheme, which enables flexible optimization of the deflecting cells and waveguide structures. Arbitrary polarization can be achieved by independently controlling the magnitude and phase of the RF power delivered to the two chains.

A complete design of the polarizable TDC system has been presented, including the electromagnetic design of the deflecting chains, the theoretical analysis and realization of the parallel-coupled waveguide, and the development of key auxiliary components including the variable power divider and the phase shifter. The proposed structure demonstrates high shunt impedance, well-controlled coupling between the deflecting cells and the parallel-coupled waveguides, stable transient behavior, and flexible polarization control.

The mechanical design of the TDC has been developed with full consideration of domestic fabrication capabilities, including disk-based machining, brazing strategy, and tuning approach. The shorter prototype has recently been fabricated and successfully tuned, which validates the fabrication and tuning technologies. The longer prototype is currently under fabrication, aiming to experimentally verify the high-power performance and polarization control in a free-electron laser environment.

Future work will focus on the development of high-dimensional phase space reconstruction algorithms based on the proposed polarizable TDC, enabling efficient extraction of multi-dimensional beam information with reduced measurement complexity. In addition, the extension of the present concept to C-band or X-band will be explored to further improve the temporal resolution for ultra-short bunch diagnostics in FEL facilities.

\begin{acknowledgments}
	The authors would like to thank strong supports from Dalian Coherent Light Source. This work is supported by the pre-research project of S$^{3}$FEL.
\end{acknowledgments}

\makeatletter
\let\auto@bib@innerbib\@empty
\makeatother

\end{document}